\PassOptionsToPackage{nopatch=footnote}{microtype}
\documentclass[fleqn,10pt]{./aux/wlscirep}
\usepackage[utf8]{inputenc}
\usepackage[T1]{fontenc}
\usepackage{graphicx}	
\usepackage{amsmath}	
\usepackage{amssymb}	
\usepackage{float} 
\usepackage{longtable}  
\usepackage{ragged2e}   
\usepackage{ulem}
\usepackage{newfloat}
\usepackage{setspace}
\usepackage{comment}
\usepackage{multirow}

\DeclareFloatingEnvironment[name={Supplementary Figure},fileext=lof]{suppfigure}
\DeclareFloatingEnvironment[name={Supplementary Table},fileext=lof]{suptable}

\newcommand{\Porb}{\mbox{$P_\mathrm{orb}$}}
\newcommand{\obj}{{V3101~Cyg}}
\newcommand{\warwick}{1}
\newcommand{\ynao}{2}
\newcommand{\eso}{3}
\newcommand{\kiel}{4}
\newcommand{\utfstm}{5}
\def\msun{M$_{\odot}$}
\newcommand{\kms}{$\mathrm{km\,s^{-1}}$ }
\newcommand{\Ion}[2]{\textnormal{#1\,\textsc{#2}}}

\newcommand{\Msun}{M$_{\odot}$}
\newcommand{\Rsun}{R$_{\odot}$}
\newcommand{\Msunyr}{M$_{\odot}$\,yr$^{-1}$}
\newcommand{\Teff}{\mbox{$T_{\mathrm{eff}}$}}
\newcommand{\logg}{\mbox{$\log{g}$}}

\title{V3101\,Cyg as a Cataclysmic Variable Born with a Brown Dwarf Donor}

\author[]{Sergio H. Ram\'irez$^{1*}$, Boris T. G\"ansicke$^{\warwick}$, Snehalata Sahu$^{\warwick}$, Diogo Belloni$^{\ynao}$, Anna F. Pala$^{\eso}$, Detlev Koester$^{\kiel}$, Odette Toloza$^{\utfstm}$, Felipe~Lagos-Vilches$^{\utfstm}$$^{,}$}

\affil[\warwick]{Department of Physics, University of Warwick, Coventry, CV4 7AL, UK}

\affil[\ynao]{International Centre of Supernovae (ICESUN), Yunnan Key Laboratory of Supernova Research, Yunnan Observatories, Chinese Academy of Sciences (CAS), Kunming 650216, China}

\affil[\eso]{European Southern Observatory, Karl-Schwarzschild-Straße 2, 85748 Garching bei München, Germany}

\affil[\kiel]{Institut für Theoretische Physik und Astrophysik, University of Kiel, 24098 Kiel, Germany}

\affil[\utfstm]{Departamento de Física, Universidad Técnica Federico Santa María, Av. España 1680, Valparaíso, Chile}

\affil[*]{sergio.ramirez.astro@gmail.com}
\begin{abstract}

\textbf{Cataclysmic variables descending from detached brown dwarf plus white dwarf binaries have long been predicted but none have been found so far. We report here on a system whose origin is best explained by said scenario: \obj.  We measured a white dwarf mass of $M_{\mathrm{wd}}=0.47\pm0.01$\,\msun\ from the analysis of far-ultraviolet \textit{HST} spectroscopy which, combined with the mass ratio of $q=M_\mathrm{bd}/M_\mathrm{wd}=0.088\pm0.013$, implies a donor-star mass of $M_{\mathrm{bd}}=0.041\pm0.007$\,\msun, well below the hydrogen burning limit. This makes \obj\ the only known object composed of both a low-mass white dwarf and a substellar companion. We modelled the past evolution of this system using MESA, and find that the standard cataclysmic variable evolutionary channel fails to reproduce the donor's estimated mass and radius, as well as the low quiescent temperature of both components~--~measured from archival photometry taken before the system experienced a $\simeq9.5$\,mag outburst in 2019. In contrast, the observed characteristics of \obj\ can be well reproduced in MESA by progenitors born with a brown dwarf companion. Based on our results, we propose \obj\ as the best candidate known to date to observationally confirm the brown dwarf plus white dwarf evolutionary channel, providing a first opportunity to quantitatively test the predictions of close binary population models.}

\end{abstract}

\begin{document}

\flushbottom
\maketitle

\thispagestyle{empty}

\section*{Main}
The evolution of cataclysmic variables, semi-detached binaries in which a low-mass star transfers matter onto a white dwarf, is driven by angular momentum loss via gravitational radiation\cite{paczynski:1967} and  magnetic wind braking\cite{rappaport:1983}. Most population models only consider cataclysmic variables born with main-sequence star donors \cite{kolb:1993,howell:2001,pala:2022}, with initial orbital periods of several hours. Angular momentum loss results in the mass of the companion, the binary separation and the orbital period decreasing, until the donor eventually reaches the hydrogen burning limit at $\Porb\simeq80$\,min, effectively becoming a brown dwarf. At this point, the thermal time-scale exceeds the mass transfer time-scale and further mass loss results in adiabatic expansion, which in turn causes an increase of the binary separation and the orbital period. Because of the long evolution timescales near this period minimum, population models predict a large number of such short-period cataclysmic variables with brown dwarf donors\cite{kolb:1999,goliasch:2015,Belloni_2018}, contrasted by only a handful of confirmed examples\cite{pala:2019,hernandez-santisteban:2018,inight:2023}. This discrepancy is subject to many ongoing observational\cite{munoz-giraldo:2024} and theoretical efforts\cite{schreiber:2023}. 

What further complicates matters and is often ignored in this context is that cataclysmic variables can also be born with brown dwarf donors and $\Porb<80$\,min, directly evolving towards longer periods upon the onset of mass transfer\cite{kolb:1999}. These systems could make up to $\simeq18$\% of the entire population of cataclysmic variables\cite{politano:2004}. The existence of this formation channel is corroborated by the identification of post-common envelope binaries with brown dwarf companions\cite{maxted:2006, rappaport:2017, casewell:2018} that will eventually evolve into cataclysmic variables. Yet, among several thousand known cataclysmic variables, only SDSS\,J150722.30+523039.8 ($\Porb=66.6$\,min) was suspected to have formed with a brown dwarf donor\cite{littlefair:2007}. However, the space motion identifies this system as a halo member, and its short period is therefore explained by the evolution of a cataclysmic variable that formed with a metal-poor main-sequence donor\cite{uthas:2011}.  \par

\begin{figure}[ht]
\centering
\includegraphics[width=\hsize]{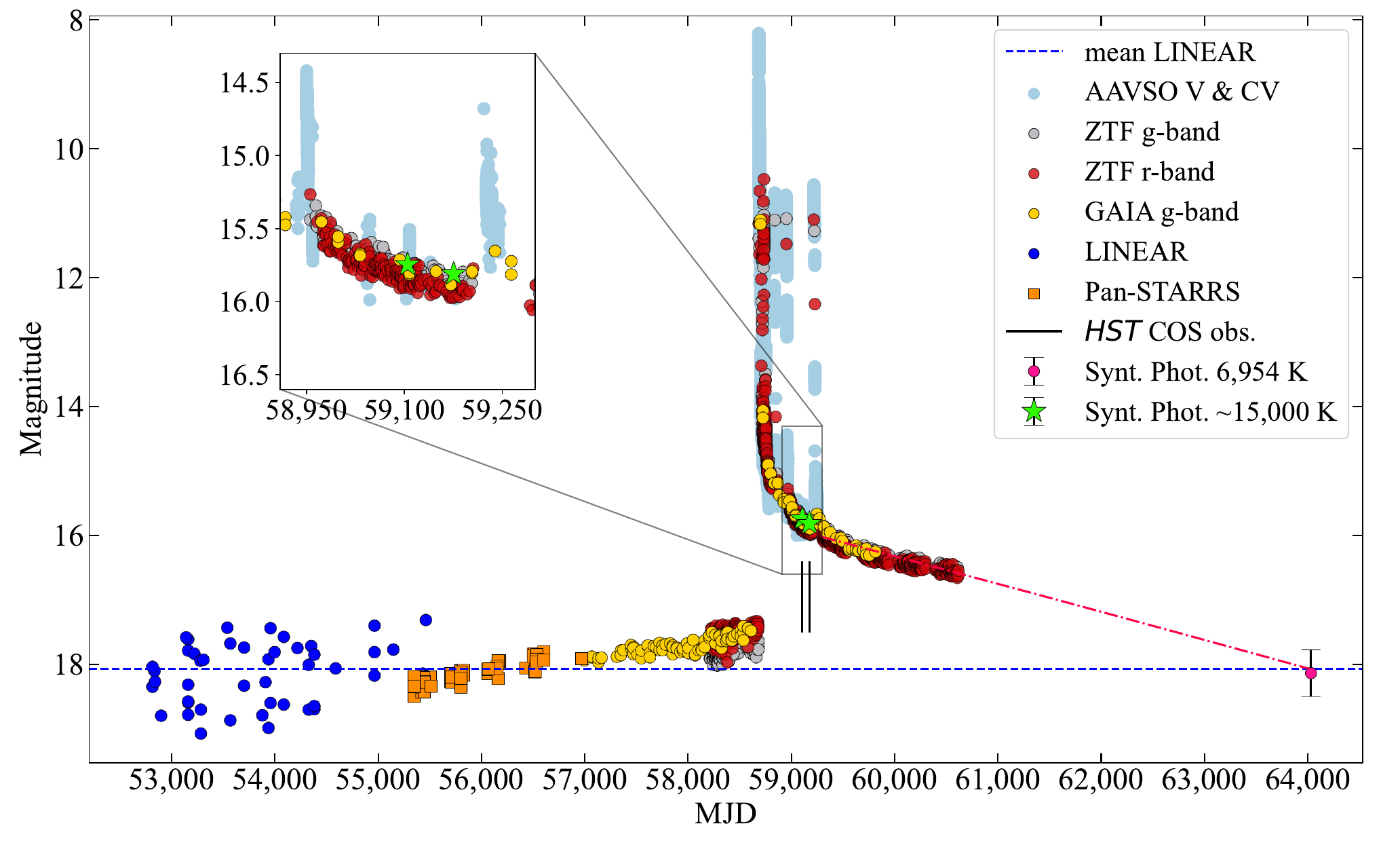}
\caption{\justifying  \textbf{Long term light curve of \obj.} The photometric data from the AAVSO V and CV filters (light blue), ZTF $g$ and $r$-band (grey and red, respectively), Pan-STARRS (orange) and \textit{Gaia} g-band (yellow) trace the evolution of the system from deep quiescence through the outburst and the re-brightenings into the fading back to quiescence. The dashed blue line indicates the quiescent magnitude of \obj\, calculated from the weighted average of the LINEAR\cite{stokes:2000} observations (blue)
, prior to the slow brightening that led to the 2019 July 12 super-outburst. The times of the two \textit{HST} observations are indicated by vertical black lines. Synthetic V-band magnitudes computed from the best-fit white dwarf models (green stars) match the observations well. The white dwarf cooled by $\simeq500$\,K within 70\,days between the \textit{HST} observations (see inset). A power law fit (red dashed-dotted line) to the post-outburst light curve (excluding the re-brightenings) intersects the quiescent brightness in 2034 February, corresponding to a white dwarf quiescent temperature of $T_{\mathrm{eff,wd,q}}=6,954\pm654\,\mathrm{K}$ (pink circle).}
\label{fig:aavso_lc}
\end{figure}

\obj~was detected by Hideo Nishimura on 2019 July 12 when it brightened to nearly 8th magnitude during a viscous thermal instability in the disc, which was followed by multiple re-brightenings\cite{tampo:2020} (see Fig.\,\ref{fig:aavso_lc}). With a distance of $d=108.3\pm0.7$\,pc\cite{gaia:2021}, \obj\ is the 16th closest cataclysmic variable identified to date\cite{pala:2020}. The system is positioned in the galactic plane and its proper motion\cite{gaia:2021} implies a tangential velocity of $v_{\bot}=23.95\pm0.16$\,\kms, which combined with our measured systemic velocity of $\gamma_{\mathrm{wd}}=40.89 \pm0.73$\,\kms(see Methods) makes it a likely member of the thin disc population. The fact that this system had never been detected in outburst prior to 2019 implies an extremely long recurrence time, and consequently a very low mass-transfer rate from the donor, which allowed the accretion disc to accumulate enough mass for the uncharacteristically large-amplitude ($\Delta\mathrm{mag}\simeq9.5$) outburst. \par

\begin{figure}[ht]
\centering
\includegraphics[width=0.9\hsize]{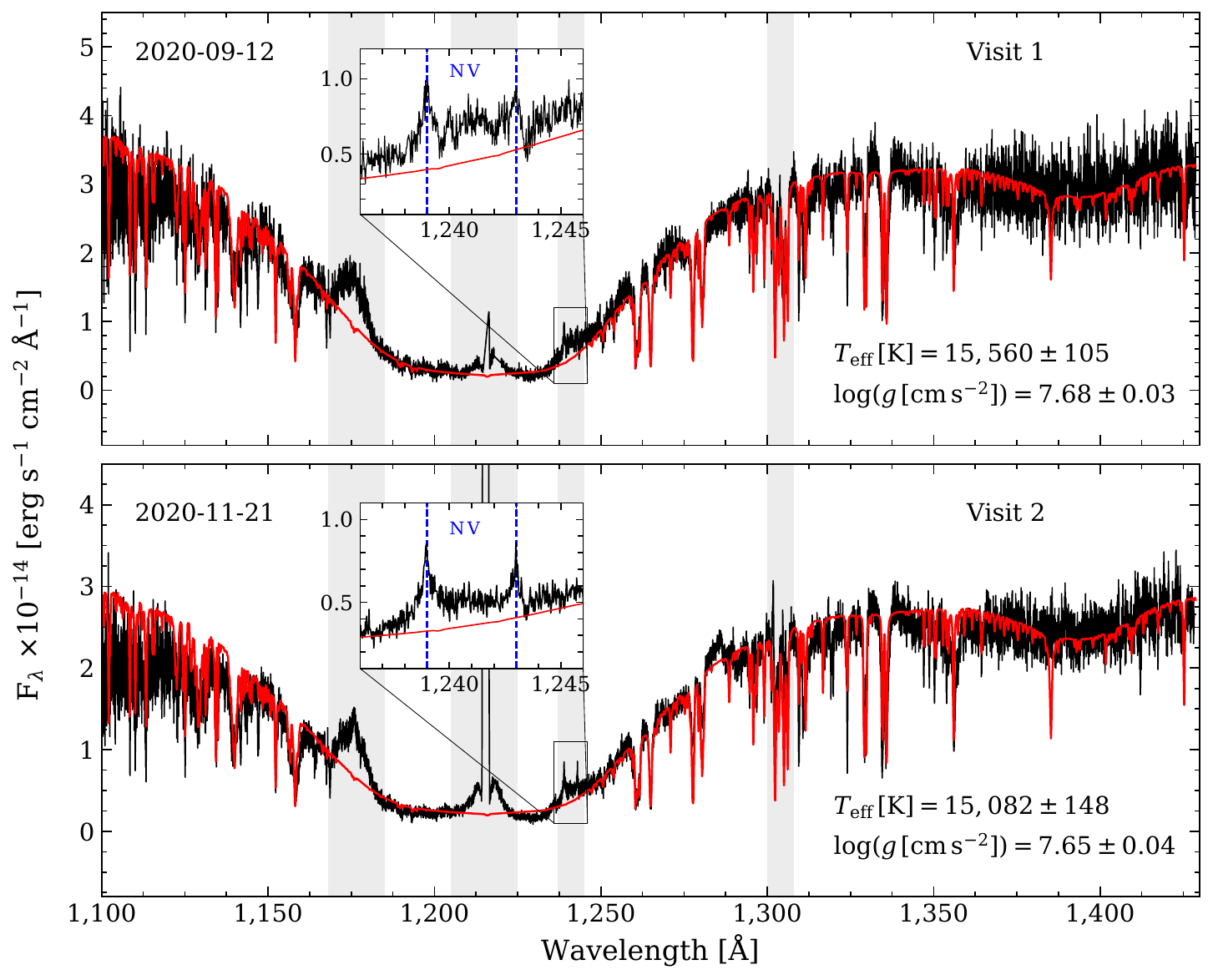}
\caption{\justifying \textbf{Average spectra of \obj.} The average COS spectrum of each of the two \textit{HST} visits is shown in black with the best-fit white dwarf model atmosphere combined with a constant flux in red. The spectral regions masked during the fitting are shown in grey. The broad Lyman $\alpha$ absorption feature confirms the hydrogen dominant atmosphere of the white dwarf. The best-fit \Teff\ and \logg\ with 1$\sigma$ errors of individual visits are labelled in the figure, where the temperature difference between the two visits reflects the cool-down of the white dwarf. The inset plot shows the N$\,${\sc v} doublet emission lines at 1,238.82\,\AA\ and 1,242.80\,\AA\ used to derive the radial velocities and compare with those from photospheric lines.}
\label{fig:average_spectra}
\end{figure}

We obtained \textit{Hubble Space Telescope} (\textit{HST}) far-ultraviolet spectroscopy using the Cosmic Origins Spectrograph (COS)\cite{soderblom:2023} in September and November 2020, following the sixth re-brightening (Fig.\,\ref{fig:aavso_lc}). The COS spectra (Fig.\,\ref{fig:average_spectra}) are dominated by an extremely broad Ly$\alpha$ absorption trough superimposed by numerous absorption lines from C, Si, and O, all arising from within the photosphere of the white dwarf. We fitted the COS spectra with model atmospheres\cite{koester:2010}, and determined an average from both visits of the white dwarf mass of $M_\mathrm{wd,cos,avg} =0.47 \pm 0.01$\,\msun (see Table~\ref{tab:atm-param} and Methods). This is amongst the lowest white dwarf masses measured in cataclysmic variables\cite{pala:2022}. 

The published mass ratio $q=M_\mathrm{bd}/M_\mathrm{wd}$ of \obj\ determined from the well-calibrated relation between the orbital period and the superhump period arising from the precession of the accretion disc during the outburst\cite{patterson:2005, kato:2013} ranges from $q\sim0.062$\cite{tampo:2020} to $q\sim0.1$\cite{neustroev:2019}. The mass of the donor of \obj\ therefore lies within the range of $M_\mathrm{bd}\sim0.03$\,\msun\ to $\sim$0.047\,\msun, well below the hydrogen burning limit ($\sim$ 0.075\,\msun \cite{Chabrier:2023}). We assumed a conservative mass ratio of $q=0.088\pm0.013$ for our calculations, which results in a donor mass of $M_\mathrm{bd}=0.041\pm0.007$\,\msun\ 

The COS spectrum contains two noticeable emission lines, the \Ion{C}{iii} 1,175\,\AA\ multiplet and the \Ion{N}{v} 1,240\,\AA\ resonance doublet. The \Ion{N}{v} line has a clear two-component structure, with a broad base and sharp emission spikes (Fig\,\ref{fig:average_spectra}). Similar sharp features from hot plasma very near the white dwarf have been detected in a number of binaries\cite{long:1999, tappert:2011}. We measured a radial velocity amplitude of $21.31\pm4.23$\,\kms\ from the sharp \Ion{N}{v} lines, which we interpret as the motion of the white dwarf (see Methods). To determine the orbital inclination of the system, we modelled the broad \Ion{C}{iii} emission line component, and find $i=42\pm5$\,deg (see Methods). Combining these two measurements with the white dwarf mass of $0.47$\,\msun\ derived above, we find a dynamical donor mass of $M_\mathrm{bd}\simeq0.04$\,\msun. 

Given the agreement of these two independent measurements of the donor mass, $M_\mathrm{bd}$, we conclude that the donor is a brown dwarf.  Whereas a small number of cataclysmic variables with similarly low-mass donors are known\cite{beuermann:2020, pala:2018}, \obj~is the only known system with a low-mass white dwarf and a brown-dwarf donor.

Besides the low mass of both its stellar components, \obj\ stands out as having one of the most extreme dwarf nova outbursts observed, with an extremely large amplitude and followed by a mix of both normal and super-outbursts. It is also likely to have one of the longest outburst recurrence times, suggesting a low mass transfer rate from the donor. During a dwarf nova outburst, the white dwarf undergoes significant heating\cite{sion:1995, godon:2003} followed by a gradual cooling over periods of weeks to years\cite{gaensicke:1996,long:2004}. The  two \textit{HST} observations taken 70\,days apart capture that cooling process, with $T_{\mathrm{eff,wd,cos,1}}=15,560\pm105\,\mathrm{K}$ and $T_{\mathrm{eff,wd,cos,2}}=15,082\pm148\,\mathrm{K}$ (Table\,\ref{tab:atm-param}). Synthetic $V$-band photometry computed from the two white dwarf models agrees well with the ground-based observations of \obj,  indicating that outside the outbursts, the optical flux is largely dominated by the white dwarf. We predict the white dwarf to return to its quiescent temperature by $\simeq2034$ (Fig.\,\ref{fig:aavso_lc}). 

\begin{figure}[ht]
\centering
\includegraphics[width=\hsize]{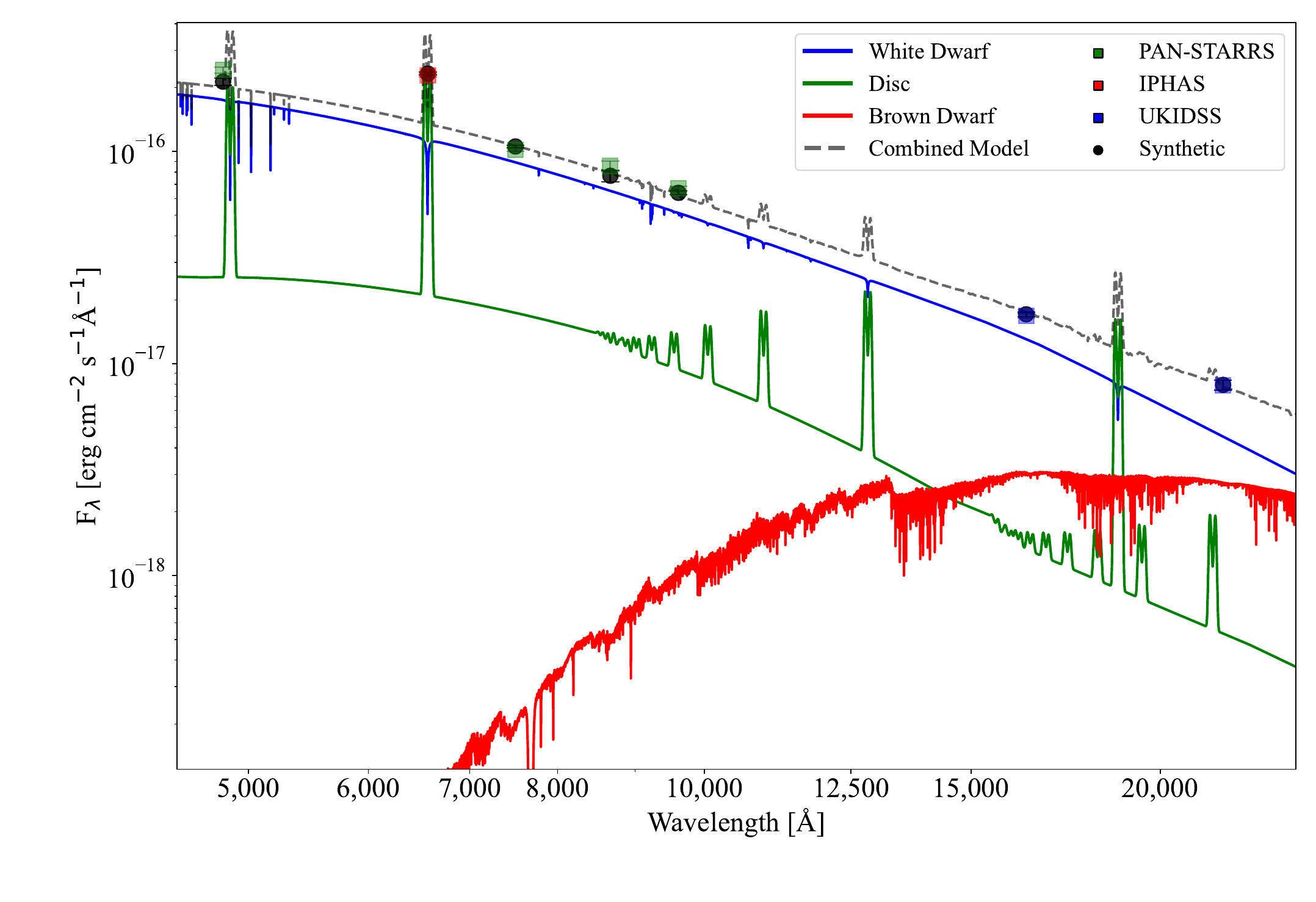}
\caption{\justifying \textbf{Spectral Energy Distribution.} Three components contribute to the flux of \obj: the white dwarf (blue), accretion disc (green), and brown dwarf (red). The black dashed line represents the best-fit combined model. The observed photometry (colour-coded squares) corresponds to the long dormant state, taken before the 2019 outburst. The synthetic photometry is plotted as dark gray circles.}
\label{fig:SED}
\end{figure}

The quiescent temperature of white dwarfs in cataclysmic variables provide a good estimate of the long-term average of the accretion rate\cite{townsley:2009}. Fitting the quiescent spectral energy distribution assembled from photometry obtained before the 2019 outburst with a three-component model  (white dwarf, accretion disc, and brown dwarf; see Fig.\,\ref{fig:SED} and Methods for details) results in $T_{\mathrm{eff,wd,q}}=6,954\pm654$\,K for the white dwarf, $T_{\mathrm{eff,disc,q}}=5,928\pm394$\,K for the accretion disc, and $T_{\mathrm{eff,bd,q}}=1,351\pm114$\,K for the donor. The average accretion rate in quiescence, $\mathrm{log}\left\langle \dot{M_{\rm}} \right\rangle_{\rm q}=-10.81\pm0.05$\,\msun$\mathrm{yr}^{-1}$, determined from the white-dwarf mass and the quiescent white-dwarf temperature \cite{townsley:2009}, is at the extreme lower end of the cataclysmic variable population\cite{pala:2022}. The low accretion rate is corroborated by the unusually low temperature of the accretion disc\cite{williams:1980}.

\begin{figure}[ht]
\centering
\includegraphics[width=0.49\linewidth]{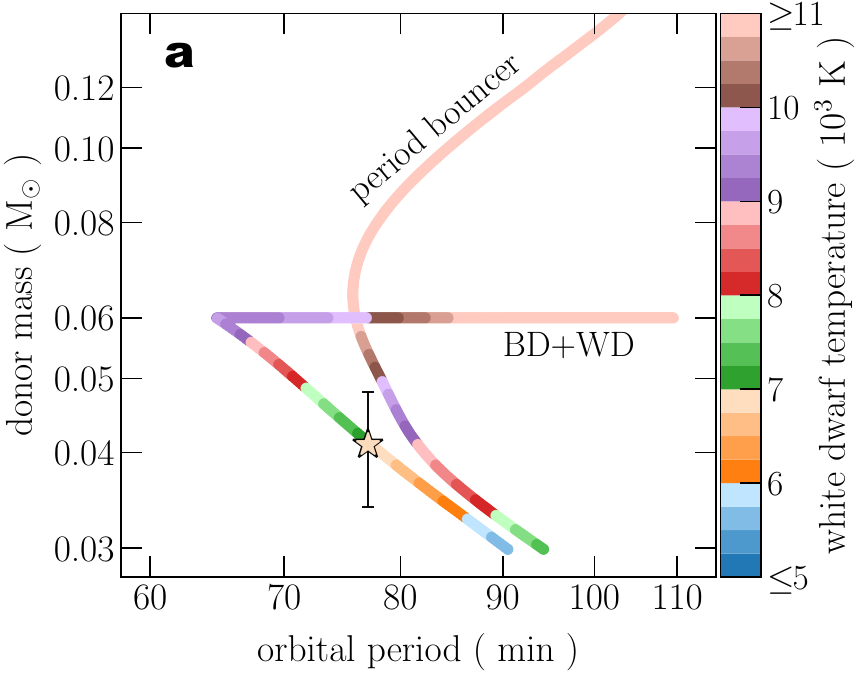}
\includegraphics[width=0.49\linewidth]{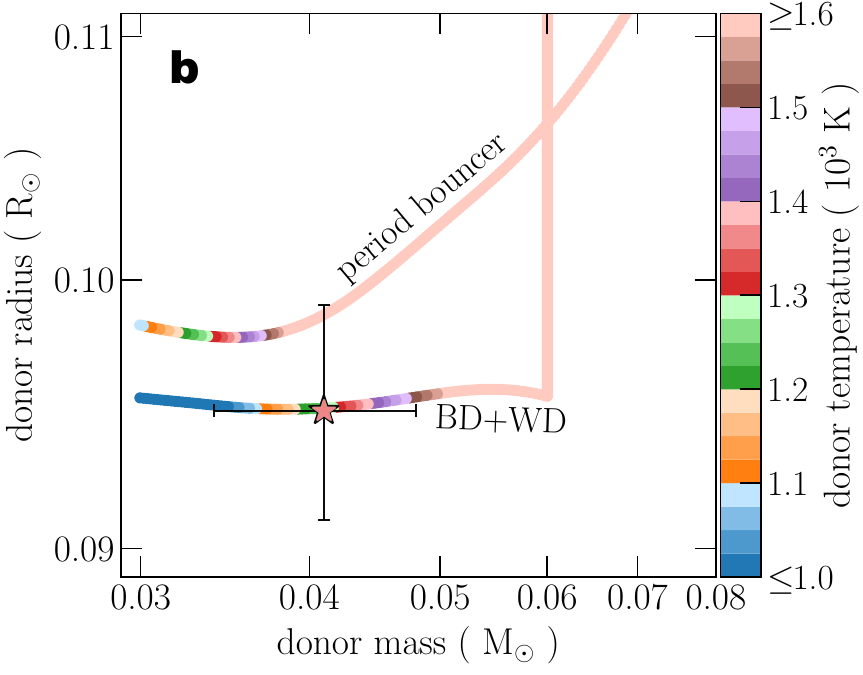}
\caption{\justifying \textbf{Comparison between observed and predicted properties with MESA.} Evolution of the donor-star mass and white-dwarf effective temperature with the orbital period (\textbf{a}). Evolution of the donor-star effective temperature with the donor-star radius-mass relation (\textbf{b}). At the observed orbital period, the period bouncer channel predicts a donor brown dwarf that is more massive, hotter, and larger than observed as well as a white dwarf that is hotter than observed. On the other hand, all properties predicted by the brown dwarf plus white dwarf channel are in excellent agreement with the observed.}
\label{fig:MESA_tracks}
\end{figure}

We explored the evolutionary history resulting in this cataclysmic variable with rather unusual properties using numerical simulations with MESA\cite{Paxton2019,Jermyn2023} of two different progenitor channels (see Methods for details):  (1) A cataclysmic variable formed with a main-sequence donor that evolves into a brown dwarf upon reaching the period minimum. (2) A detached brown dwarf plus white dwarf pair that initially evolves to periods below the period minimum before starting mass transfer and evolving back towards longer periods. A cataclysmic variable with a main-sequence donor evolving into a brown dwarf fails to match the low temperatures of both the donor and the white dwarf (and consequently the low mass-transfer rate) at the observed orbital period. By contrast, these simulations strongly favour the brown dwarf plus white dwarf genesis, which reproduces the system's current parameters (Fig.\,\ref{fig:MESA_tracks}, Table\,\ref{tab:modelling}), showing a better match to the donor’s low mass and radius.

We conclude that \obj, with an unusually low-mass white dwarf harbouring a cool substellar donor, and low mass-transfer rate, is the strongest candidate so far of a cataclysmic variable born with a brown-dwarf donor. Taking the 42 cataclysmic variables known within 150\,pc \cite{pala:2020} as representative sample would suggest that this evolution channel only contributes $\simeq2$ per cent to the total population, much lower than the $\simeq18$ per cent predicted by the theoretical models\cite{politano:2004}. However this low percentage must be interpreted with caution as a lower limit, given the inherent difficulty of detecting systems like \obj\ during their long dormant states.

\clearpage

\clearpage

\begin{table}[ht]
\centering
\caption{\justifying{Atmospheric parameters of the post-outburst white dwarf obtained from the spectral fitting.  Note that the effective temperature ( $T_{\mathrm{eff,wd,cos}}$) and surface gravity ($\log(g)_{\rm wd, cos}$) were measured directly from the spectral fitting, while the mass ($M_{\rm wd,cos}$) and radius ($R_{\mathrm{wd,cos}}$) were then derived from the mass-radius relationship. Uncertainties correspond to 1$\sigma$ statistical errors derived from the $\chi^2$ minimisation.}} 
\label{tab:atm-param}
\setlength\tabcolsep{10.0pt}
\renewcommand{\arraystretch}{1.5} 
\begin{tabular}{lccc}
\hline
Parameter          &   Visit 1  &     Visit 2 \\\hline
  $T_{\mathrm{eff,wd,cos}}$  [$\mathrm{K}$]     & $15,560 \pm 105$   &   $15,082 \pm 148 $       \\
  $\log(g)_{\rm wd,cos}$     & $7.68\pm 0.03$ & $7.65 \pm 0.04$    \\
  $M_{\mathrm{wd,cos}}$   [$M_\odot$] & $0.48 \pm 0.01$     & $ 0.46 \pm 0.01$       \\

  $R_{\mathrm{wd,cos}}$ [$R_\odot$]  & $0.0164 \pm 0.0002$  & $0.0168\pm 0.0002 $ \\
  constant flux [erg s$^{-1}$ cm$^{-2}$ \AA] & $1.81\times10^{-15}$ & $1.78\times10^{-15}$\\
\hline
\end{tabular}
\end{table}

\begin{table}[ht]
\centering
\caption{\justifying{Parameters derived from the observations, as well as those predicted by the MESA models of V3101~Cyg assuming either a period bouncer nature or a descendant of a detached brown dwarf plus white dwarf binary. The observed orbital period ($P_{\rm orb}$) was adopted from the literature\cite{neustroev:2019}. The observed average white dwarf mass ($M_{\rm wd,cos,avg}$) was determined from the two visits of \textit{HST} COS spectroscopy. With this mass value combined with the orbital period and our conservative choice of mass ratio ($0.0880\pm0.013$) the brown dwarf mass and radius were determined. Finally, the observed quiescent temperatures of both components and the white dwarf quiescent radius were determined from pre-outburst photometry. The abbreviations used throughout the text are also included.}} 
\label{tab:modelling}
\setlength\tabcolsep{10.0pt} 
\renewcommand{\arraystretch}{1.5} 
\begin{tabular}{lcccc}
\hline 
parameter&Abbr. & observed & \multicolumn{2}{c}{predicted} \\
\vspace{-0.25cm}
 & & &period  & brown dwarf $+$ \\
 & & & bouncer & white dwarf \\
\hline
orbital period [min] & $P_{\rm orb}$                      & $77.07\pm0.02$     & $77.05$   & $77.07$   \\
white dwarf mass [\Msun] & $M_{\rm wd,cos,avg}$                  & $0.47\pm0.01$      & $0.47$    & $0.47$ \\
brown dwarf radius [\Rsun]  & $R_{\rm bd}$               & $0.095\pm0.004$    & $0.104$  & $0.095$ \\
brown dwarf mass [\Msun]  & $M_{\rm bd}$                 & $0.041\pm0.007$    & $0.054$  & $0.041$ \\
white dwarf quiescent temperature [K] &$T_{\rm eff,wd,q}$      & $6,954\pm654$       & $10,535$   & $7,108$ \\ 
white dwarf quiescent radius [\Rsun] & $R_{\rm wd,q}$                & $0.0152\pm0.0003$  & $0.0160$  & $0.0154$ \\
brown dwarf quiescent temperature[K]& $T_{\rm eff,bd,q}$      & $1,351\pm 114$       & $2,235$    & $1,286$ \\
\hline
\end{tabular}
\end{table}

\clearpage

\section*{Methods}

\subsection*{Observations and Data Reduction}

\textbf{COS Spectroscopy.} We obtained far-ultraviolet (FUV) spectroscopy of V3101\,Cyg (Programme ID 16069) with the Cosmic Origins Spectrograph (COS)\cite{soderblom:2023} on board the \textit{Hubble Space Telescope} (\textit{HST}) using the Primary Science Aperture (PSA), which has a 2.5" diameter. A first visit with four consecutive spacecraft orbits was obtained on 2020 Sep 12. However, because of problems in re-acquiring the guide stars, the COS shutter remained closed during the second and half of the third spacecraft orbit, reducing the orbital phase coverage of the FUV spectroscopy. Consequently, a second four-orbit visit was performed on 2020 Nov 21. The details of the observations are listed in Supplementary Table\,\ref{tab:obs}. 

The COS spectroscopy was obtained using the G130M grating centred either on 1,291\,\AA\ or 1,222\,\AA\ (see Supplementary Table\,\ref{tab:obs}), with a spectral coverage over a range of $\simeq1,130-1,430$\,\AA, and a spectral resolution of $R\simeq18,000$ at the central wavelengths. All permitted FP-POS positions ($1-4$) were used, which move the spectrum slightly in the dispersion direction to improve signal-to-noise ratio and reduce the effect of detector artifacts. COS operates two detectors which are separated by a gap. In the 1,291\,\AA\ central wavelength configuration, this results in a gap in the spectral coverage between $\simeq1,274-1,291$\,\AA; for the 1,222\,\AA\ setup that gap is at $\simeq$1,207–1,223\,\AA. 

A broad Ly\,{$\alpha$} absorption dominates the COS spectra (See Fig.~\ref{fig:average_spectra}) which is a distinctive characteristic of the white dwarf and commonly detected in cataclysmic variables with low accretion rates\cite{pala:2017}. Also typical of these systems is the fact that the flux in the core of Ly\,$\alpha$ does not drop to zero, indicative of an additional continuum contribution of unclear  origin\cite{toloza:2016}. A prevailing explanation to this continuum emission is that it originates in the boundary layer between the white dwarf and the innermost region of the accretion disc\cite{godon:1995}. Furthermore, the spectra show the presence of the C\,\textsc{iii}~1,175\,\AA\ multiplet and the N\,\textsc{v}~1,240\,\AA\ resonance doublet in emission (see Emission Line Modelling).

The COS observations were obtained in \textsc{time-tag} mode which records the arrival time and position on the detector for each individual photon. This allows the observations to be split into arbitrarily short sub-exposures. Our observations were split into $\simeq8$\,min exposures, i.e., $\simeq1/10$ of the orbital period, to avoid Doppler-smearing of the spectral features due to the orbital motion of the white dwarf. We did this by running the \textsc{splittag} Python module. After splitting the \textsc{corrtag} files into shorter segments we ran the  CalCOS calibration pipeline \cite{soderblom:2023}  to re-extract the one-dimensional spectra. For the FUV channel, the pipeline includes pulse-height filtering and geometric correction, as well as flat field, deadtime, and Doppler correction, returning the one-dimensional, wavelength-calibrated spectra with the count rates converted to flux densities. Splitting the spectra in sub-exposures allowed us to implement a radial velocity analysis to obtain the white dwarf's orbital motion (see Radial Velocity Analysis of the White Dwarf), as well as the radial motion of the N\,\textsc{v} emission lines (see Radial Velocity of the N\,\textsc{v} Emission Lines). \textsc{time-tag} data collection mode also allows to study time variability by extracting a lightcurve from the observations (see COS Lightcurve Analysis).

\textbf{Archival Optical Photometric Lightcurve.} The \textbf{long-term} optical variability of \obj\ (see Fig.~\ref{fig:aavso_lc}) was analysed using photometric data from the AAVSO archive ($V$ and $CV$ bands), the Zwicky Transient Facility (ZTF, $g$ and $r$ bands), Pan-STARRS($g, i, z$ and  $y$ bands) and \textit{Gaia} ($g$ band). We also retrieved white-light photometry from the Lincoln Near-Earth Asteroid Research Project (LINEAR)\cite{stokes:2000}, which were taken over $\sim10\,\mathrm{yrs}$ before the 2019 outburst. We therefore assumed the weighted average of the LINEAR observations as the intrinsic quiescent level of \obj.
The lightcurve shows a progressive increase of brightness right until the onset of the outburst occurs, consistent with predictions of the disc instability model\cite{osaki:1995}. In fact, the observations show the rise commences in MJD$\sim$55,000, that is, $\sim10$\,yrs before the 2019 outburst. To our knowledge, this is the longest documented increase in brightness preceding an outburst event of a dwarf nova. During the outburst, the brightness very rapidly rose by  $\approx-9.5$~magnitudes reaching a peak at $V\approx8.5$~mag that lasted $\simeq24$~days. It was followed by a series of seven re-brightenings that reached a magnitude of $\approx11$\,mag (A detailed description of the re-brightenings can be found in the literature\cite{hameury:2021}). 

The quiescent interval increases between the subsequent re-brightenings, and the quiescent magnitude decreases progressively throughout the evolution following the initial outburst, as the white dwarf cools. No significant re-heating appears to occur during the re-brightenings. The system has not yet recovered the quiescent level observed before the initial 9.5-mag outburst. We fitted a power law to the quiescent data obtained after the last re-brightening, and estimated the white dwarf will cool to its pre-outburst temperature by $\sim2034$ (see Fig.\,\ref{fig:aavso_lc}). The \textit{HST} observations were obtained in between the sixth and seventh re-brightenings. 

\textbf{Pre-outburst H$\alpha$ emission.} We positioned \obj\ within a ($r'-$H$\alpha$) versus ($r'-i'$) colour-colour diagram constructed from a catalogue\cite{witham:2008} of 4,853 point source H$\alpha$ emission-line objects selected from the INT/WFC Photometric H$\alpha$ Survey (IPHAS)\cite{drew:2005} (see Supp. Fig.~\ref{fig:iphas}). The diagram shows \obj\ as a strong H$\alpha$ emitter, and highlights the effectiveness of this selection method to detect cataclysmic variables from H$\alpha$ excess developed in the literature\cite{witham:2006}. This approach is not biased against short-period systems, since these intrinsically faint objects with low mass transfer rates usually have large Balmer equivalent widths. Therefore, large-area deep H$\alpha$ surveys (e.g. J-PLUS\cite{jplus:2019}) are an ideal source of identifying systems with extremely long outburst recurrence times, such as \obj.

\subsection*{White Dwarf Atmospheric Parameters}
We obtained the initial atmospheric parameters ($T_{\rm eff,wd,cos}$ and ${\rm log}(g)_{\rm wd,cos}$) of the white dwarf from fitting synthetic spectra\cite{koester:2010} to the flux-calibrated COS spectrum of each sub-exposure from both visits. Prior to the fit, we masked the spectral regions that are affected either by airglow (Ly\,$\alpha$ 1,215.67\,\AA, O\textsc{i} triplet from $1,302.16-1,306.02$\,\AA) or by intrinsic emission lines (C\textsc{iii} $1,174.93-1,176.37$\,\AA, N\textsc{v} 1,238.82 and 1,242.80\,\AA) see Fig.\,\ref{fig:average_spectra}. To model the continuum and broad Ly\,$\alpha$ absorption feature, we generated white dwarf atmospheric model grids\cite{koester:2010} for hydrogen atmospheres including metal absorption lines for C, O, and Si which are clearly detected in the COS data and fixing the rotational broadening ($v \sin i$) to $50\,\mathrm{km\,s^{-1}}$ and abundances to an initial value that best matches the spectral absorption features visually. We reddened the model fluxes adopting a reddening value of $E(B-V)=0.011$, obtained from the STructuring
by Inversion the Local Interstellar Medium (Stilism) reddening map\cite{lallement:2018}, and then scaled the model fluxes using \textit{Gaia} parallax and a mass-radius relation\cite{Althaus_2013,Camisassa_2016,Camisassa_2017,Camisassa_2019}. We combined the scaled model fluxes with a constant flux across the COS wavelength range to account for the additional flux in the core of Ly$\alpha$, following a standard $\chi^2$ minimisation technique. The constant flux may arise from the disc or boundary layer, i.e. the interface between the white dwarf and the accretion disc \cite{godon:2017,pala:2017,Hause:2017,pala:2022}. Next, fixing the \Teff, \logg\ and constant flux to an initial best-fit value for each sub-exposure, we fitted the models to each sub-exposure in the wavelength range $1,250-1,310$\,\AA\ which contains strong absorption lines of Si, C and O in order to determine the $v \sin i$ and orbital-phase dependent radial velocity of the white dwarf. The radial velocities were then used to compute the orbital period of \obj\ (See Radial Velocity Analysis of the White Dwarf). We found a best-fit value of $v \sin i=47\,\pm{4}\,\mathrm{km\,s^{-1}}$ by averaging over the fit results from the individual sub-exposures. Finally, fixing the white dwarf models to this $v \sin i$ value, we re-fitted the COS spectra for $T_{\rm eff,wd,cos}$ and ${\rm log}(g)_{\rm wd,cos}$, and hence the mass for each visit independently (as the two visits have different flux levels reflecting the cooling of the white dwarf). The best-fit parameters for each visit are provided in Table\,\ref{tab:atm-param} and our best fit model is shown in Fig.\,\ref{fig:average_spectra}. We note that the mass of the white dwarf is not changing during the post-outburst cooling, and the values determined from ${\rm log}(g)_{\rm wd,cos}$ measured for both visits, and the mass-radius relation, are indeed consistent with each other.

\subsection*{Metal Abundances}
We detect strong absorption lines of several elements including C\,\textsc{i}, C\,\textsc{ii}, O\,\textsc{i}, Si\,\textsc{ii}, and, Si\,\textsc{iii}, in the COS spectrum. We measured photospheric abundances of \obj\ using COS sub-exposures of individual visits. Keeping the $T_{\rm eff,wd,cos}$ and ${\rm log}(g)_{\rm wd,cos}$ fixed to 15,170\,K and 7.66 respectively corresponding to the average values of the two visits, we generated a white dwarf model grid with abundances (defined as $\mathrm{\log(Z/H)}$ where Z represents the number abundance of that element with respect to H) ranging from $-10$ to $-3$ in steps of 0.5\,dex\cite{koester:2010}. Since $v \sin i$ and the photospheric abundances can be correlated in the fit, we fixed $v \sin i=47\,\mathrm{km\,s^{-1}}$, as determined above. We derived the abundances $\mathrm{\log(Si/H)}$, $\mathrm{\log(C/H)}$, and $\mathrm{\log(O/H)}$ by fitting the models (combined with a constant flux) for the two visits to the individual sub-exposures in spectral regions covering Si\,\textsc{ii} (1,260.42\,\AA, $1,264-1,265$\,\AA), Si\,\textsc{iii} ($1,294-1,301$\,\AA), O\textsc{i} (1,152.15\,\AA, $1302.16-1306.02$\,\AA) and C\,\textsc{i} (multiplet around 1,329\,\AA) lines (Supp. Fig.\,\ref{fig:cos_metal_fit}), varying $\mathrm{log(Z/H)}$ and the line-of-sight velocity, following a standard $\chi^2$ minimisation technique. We included the contribution of interstellar medium absorption lines in the fits to the Si\,\textsc{ii} (1,260.42\,\AA), O\,\textsc{i} (1,302.16\,\AA), and Si\,\textsc{iii} (1,304.37\,\AA) spectral regions to accurately measure the abundances of these two elements\cite{williams2025}. Finally, we computed the abundances and their corresponding 1$\sigma$ uncertainties from the average and standard deviation of best-fit abundances obtained from individual sub-exposures (Supplementary Table\,\ref{tab:metal-param}). We do not detect absorption lines of Fe\,\textsc{ii} (which has transitions in the range $1,140-1,152$\,\AA) and S\,\textsc{ii} ($1,250-1,259$\,\AA), hence, we determined upper limits\cite{williams2025} of $\mathrm{\log(Fe/H)}<-5.6$ and $\mathrm{\log(S/H)}<-4.8$. Overall, we find that the abundance ratios of C/Si and O/Si agree within $\pm2\sigma$ with those of the Sun\cite{lodders2003}, indicating that the donor star in \obj\ has not undergone significant chemical evolution, i.e. it is not the stripped core of a previously much more massive star, an evolutionary path that can lead to ultra-short period cataclysmic variables\cite{thorstensen:2002}.

\subsection*{Radial Velocity Analysis of the White Dwarf} \label{sec:period_wd}
Fitting white dwarf models to the COS sub-exposures in the wavelength range $1,250-1,310$\,\AA, which contains strong metal absorption lines, we determined the radial velocity at the respective orbital phase of each sub-exposure (see White Dwarf Atmospheric Parameters).
Because the two \textit{HST} visits were separated by $\simeq1,300$ orbital cycles, we analysed their radial velocity data separately. We computed a Lomb-Scargle periodogram \cite{lomb:1976,scargle:1982} for both visits (Supp. Fig.\,\ref{fig:periodograms}). The first and second visits display strong signals at the periods of $P_1=76.85\pm0.72$\,min and $P_2=76.04\pm1.01$\,min, respectively, both with significance levels exceeding 99 percent (obtained from the False Alarm Probability). We pre-whitened the radial velocity data from both visits with their respective periods and computed again Lomb-Scargle periodograms, which did not reveal any further significant signals.

The two periods found from the white dwarf radial velocities are consistent with each other, and their average $P_{\mathrm{avg}}=76.44\pm0.62$\,min, agrees within uncertainties with the value reported in the literature\cite{neustroev:2019} of $P_{\mathrm{orb}}=77.07\pm0.02$\,min, obtained from the radial velocity analysis of the H$\alpha$ emission line. Given that the latter value is better constrained by a smaller error, we adopt it as the orbital period of the white dwarf for the rest of our calculations.

Next we fitted a circular orbit to the radial velocities, again, separately for each visit: 
\begin{equation}
V(t) = \gamma + K_1 \sin\left(2\pi\frac{t - t_0}{P_\mathrm{orb}}\right),
\label{radvel}
\end{equation}
where $\gamma$ is the systemic velocity, $K_1$ the amplitude, $t_0$ the time of inferior conjunction of the donor, and $P_{\mathrm{orb}}$ is the orbital period.  The latter was fixed to $\mathrm{P_{orb}}=77.07\pm0.02$\,min in Equation \ref{radvel}, and therefore only the other three parameters were left free.
The optimal fit for each of the visits are shown in Supplementary Figure~\ref{fig:orbital_fits}. The optimal parameters of both visits are listed in Supplementary Table~\ref{tab:orbital-params}. We note that the amplitude, $K_1$, and the systemic velocity, $\gamma$, agree within the uncertainties for both visits. We therefore adopt the average from both visits as the white dwarf parameters: $K_{\rm wd}=22.61\pm1.03$\,\kms and $\gamma_{\rm wd}=40.89\pm0.73$\,\kms.\par
Using the measured systemic velocity, combined with the tangential velocity of $v_{\bot}=23.95\pm0.16$\,\kms (derived from its observed astrometry\cite{gaia:2021}), we calculated the Galactic space velocities (U,V,W) and corrected them to the Local Standard of Rest (LSR)\cite{schoenrich:2010}. The resulting total velocity, $V_{\rm tot}=60.6\pm$0.4\,\kms, is consistent with thin-disc kinematics, although at the high-velocity end of the distribution\cite{bensby:2003,nissen:2004,daSilva:2024}.

\subsection*{Radial Velocity of the N\,\textsc{v} Emission Lines}
As shown in Fig.\,\ref{fig:average_spectra}, the N\,\textsc{v} doublet ($1,239$\,\AA\ and $1,243$\,\AA) is present in emission in the spectra. These same features were detected in strong absorption in the prototype cataclysmic variable U\,Geminorum, presumably originating in a region close to the white dwarf surface\cite{long:1999}. To verify this assessment, we performed a radial velocity analysis of these lines, by fitting a double Gaussian profile with a separation fixed to the laboratory velocity difference between the two N\,\textsc{v} components and otherwise followed the methodology described in the previous section (Radial Velocity Analysis of the White Dwarf).
 
Among the weak signals in the Lomb-Scargle periodogram of the first visit, $\approx79$\,min is present, although not dominant. The periodogram of the second visit shows a weak and broad peak at $\approx75$\,min (see Supp. Fig.\,\ref{fig:periodograms}). None of these signals are statistically significant, likely due to the low signal-to-noise ratio of the N\,\textsc{v} emission; nonetheless the average of both visits, $\approx$77\,min, agrees with the white dwarf orbital period\cite{neustroev:2019}. 

The orbital fit (see Supp Fig.\,\ref{fig:orbital_fits}), fixing the period to that of the white dwarf ($P_{\mathrm{orb}}=77.07\pm0.02$\,min), shows a clear radial velocity modulation with fitted parameters that agree within $1\sigma$ to those obtained for the white dwarf (see Supplementary Table\,\ref{tab:orbital-params}). This is highly suggestive that the N\,\textsc{v} doublet indeed originates in a region close to the white dwarf's surface and follows its orbital motion. This implies the presence of hot, optically thin material in the line of sight that co-orbits with the white dwarf. The inner regions of the accretion disc are ruled out as a location of this gas, as the high Keplerian velocity would broaden the N\,\textsc{v} lines way beyond their observed widths. A likely hypothesis is that this hot gas represents the interface between the accretion disc and the white dwarf, either in a form of a boundary layer\cite{Kippenhahn:1978,hertfelder:2013} or a siphon flow from the inner disc\cite{meyer:1994}, although in either scenario, the velocity dispersion in that region has to be low. As a final comment, we note that narrow H$\alpha$ and He emission lines tracing the motion have been detected in both detached, wind-accreting white dwarf binaries\cite{tappert:2011} and some AM\,CVn systems\cite{kupfer:2016}, suggestive that these features are most commonly detected in systems with low accretion rates.

\subsection*{COS Lightcurve Analysis}
The \textit{HST}-COS \textsc{time-tag} data collection mode allows us to extract a lightcurve from the spectroscopic observations. This was performed with the \textsc{lightcurve}\cite{ely:2015} Python package, implementing five-second bins and masking the geocoronal emission lines from Ly$\alpha$ ($\simeq1,216$\,\AA) and O\,\textsc{i} ($\simeq1,300$\,\AA). The lightcurves of both visits are shown  in Supplementary Figure\,\ref{fig:lightcurve}.  A Lomb-Scargle periodogram computed from these lightcurves reveals a  complex structure (Supp. Fig.\,\ref{fig:lc_periodogram}). However, we find that this structure is fully reproduced by a photometric variability at the orbital period plus the window function arising from the gaps in each of the two \textit{HST} visits of \obj. For the second visit, the strongest signal in the power spectrum is shifted by $\simeq1\,\mathrm{c/d}$. This can be explained by an additional source of non-periodic flickering particularly present in observations 5 and 6 (as numbered in Supp. Fig.\,\ref{fig:lightcurve}). Lomb-Scargle periodograms computed from the COS light curves pre-whitened with the orbital signal contain no significant signals (Supp. Fig.\ref{fig:lc_periodogram}). This corroborates that the orbital period is the only periodical signal present in the lightcurve data.

The above is an important conclusion, as it rules out the presence of white dwarf pulsations\cite{toloza:2016}, double humps from accretion driven by spiral shocks\cite{pala:2019}; or hot spots on the white dwarf, which can complicate the interpretation of the white dwarf effective temperature and radius measured from the COS spectra, affecting in turn the white dwarf mass measurements. The analysis of the COS light curve corroborates that the white dwarf parameter values obtained in the spectral fit (see White Dwarf Atmospheric Parameters and Supplementary Table~\ref{tab:atm-param}) are reliable.

\subsection*{Orbital Inclination}

\textbf{Mass Function Calculation.} Adopting the orbital period of $P_{\mathrm{orb}}=77.07\pm0.02$\,min\cite{neustroev:2019} and the average amplitude from both visits of $K_{\rm wd}=22.60\,\pm1.06\,\mathrm{km\,s}^{-1}$, as the orbital velocity of the white dwarf (see Radial Velocity Analysis of the White Dwarf), results in a mass function of the donor of: 
\begin{equation}
f(M_{\mathrm{bd}})=\frac{(M_{\mathrm{bd}}\sin{i})^3}{(M_{\mathrm{wd}}+M_{\mathrm{bd}} )^2}=\frac{P_{\mathrm{orb}}K_{\mathrm{wd}}^3 }{2\pi G}=0.00006(9)\,M_{\odot}
\label{eq:mfunc-inc}
\end{equation}
Where $M_{\mathrm{wd}}$ is the mass of the white dwarf, $M_{\mathrm{bd}}$ is the mass of the donor and $i$ is the orbital inclination of the system. We solved Eq.~\ref{eq:mfunc-inc} for the inclination $i$, fixing $M_{\mathrm{wd,cos,avg}}=0.47\pm0.01\,M_{\odot}$ (see White Dwarf Atmospheric Parameters). We used different mass ratio values calculated from $\epsilon-q$ relations of different superhump stages\cite{kato:2013,mcallister:2019}. The values range from 0.1\cite{neustroev:2019} down to 0.062\cite{tampo:2020}, constraining the inclination within the range of $33^{\circ}-60^{\circ}$ (see Supp. Fig.\,\ref{fig:inclination_mass_function}).  We note that even the highest reported value of $q\sim0.1$\cite{neustroev:2019} results in a companion mass of $\sim0.047$\,\msun, well below the hydrogen burning limit. However, that estimate was calculated for the stage A superhump period of \obj\ using a relation calibrated with stage B periods\cite{patterson:2005,neustroev:2019,tampo:2020}. On the other hand, the second highest reported estimate of q=0.0880(9)\cite{tampo:2020} is arguably the least affected by instabilities of the available superhump periods\cite{kato:2013,tampo:2020}. To account for systematics of this mass ratio, we calculated the standard deviation of the different $q$ estimates and assumed it as the 1$\sigma$ uncertainty. For this calculation we also included a non-published value of $q=0.078\pm0.005$, resulting from stage A superhumps\cite{tampo:2020,mcallister:2019}. Therefore, we adopted $q=0.088\pm0.013$ as a conservative choice for our calculations in the remainder of the paper. This results in an inclination of $i=38\pm8^{\circ}$, which agrees within $1\sigma$ with our independent inclination estimate of $i=42.5\pm2.5$ (see Inclination Estimate via Emission Line Modelling), which corroborates our choice of mass ratio.

\textbf{Inclination Estimate via Emission Line Modelling.}
The broad emission C\,\textsc{iii}~1,175\,\AA\ multiplet provides an independent method to estimate the orbital inclination. Assuming that the C\,\textsc{iii} line arises in the accretion disc, the broadening of the multiplet emission arises from the Keplerian velocities within the disc. 

We modelled the C\,\textsc{iii} emission using an analytical expression for the line profile arising from a Keplerian disc with a radial intensity distribution\cite{smak:1981}, where we fixed the white dwarf mass and radius to the values measured from the COS spectra (Table\,\ref{tab:atm-param}), and we fixed the inner disc radius to be equal to the white dwarf radius, i.e. $R_\mathrm{disc,in}=R_\mathrm{wd,cos}$. We then modelled the observed region around the C\,\textsc{iii} line as the sum of the best-fit white dwarf model and the constant flux of the ``second component'' (see White Dwarf Atmospheric Parameters). Each line of the multiplet was broadened with the disc rotation and intensity distribution\cite{smak:1981} and the total C\,\textsc{iii} emission line was then computed as the sum of the six multiplet components, where the relative strengths of the individual components were scaled by their Einstein coefficients $A_{ki}$ provided by the National Institute of Standards\cite{kramidaetal16-1}. The total flux of the C\,\textsc{iii} emission lines was then varied to match the observed excess in the wavelength range $1,165-1,185$\,\AA. 

With the model set up as above, we performed a grid search with the orbital inclination $i$ ($0-90^\circ$), the outer disc radius ($0.2\le R_\mathrm{disc,out}\le 0.25$\,\Rsun, see the discussion of the tidal truncation radius in Pre-outburst System Parameters) and the power-law index ($0\le\alpha\le2.5$ in steps of 0.5) describing the radial intensity distribution\cite{smak:1981} as free parameters, minimising the reduced $\chi^2$ across the considered wavelength range. The best-fit parameters were $i=42.5\pm2.5^\circ$, with a strong preference for $\alpha=2$ to 2.5, typical of the accretion discs in cataclysmic variables\cite{smak:1981}. The optimal inclination parameter of the fit is within 1$\sigma$ of the estimate obtained from the mass function ($i=38\pm8^{\circ}$) for our selected mass ratio of $q=0.088\pm0.013$ (see Mass Function Calculation).

The best-fit C\,\textsc{iii} line profile has the canonical double-peaked shape of a Keplerian disc\cite{horne:1986-1} and matches the observed emission line well with the exception of the line core, which has an extra narrow emission component. Given that we detect sharp N\,\textsc{v} emission from near the white dwarf (see Radial Velocity of the N\,\textsc{v} Emission Lines), we added a narrow C\,\textsc{iii} component in the model described above, again scaling the six multiplet components by their $A_{ki}$ coefficients, broadened by the white dwarf rotation, $v \sin i=47\,\mathrm{km\,s^{-1}}$, and scaled to minimise the discrepancy between the model and the observed COS spectrum in the core of the C\,\textsc{iii} emission line. The final combined model reproduces the entire region of the C\,\textsc{iii} very well (Supp. Fig.\,\ref{fig:ciii_fit}). 

We conclude that modelling the C\,\textsc{iii} emission line results in an independent estimate of the orbital inclination that is within $1\sigma$ of the value derived from the radial velocity amplitude of the white dwarf (see Mass Function Inclination). Taking the value determined here at face value, and fixing the white dwarf mass in Equation ~\ref{eq:mfunc-inc}, would result in a donor mass of $M_\mathrm{bd}=0.038\pm0.007$\,\Msun, i.e. within $1\sigma$, but somewhat lower than implied by our adopted mass ratio ($q=0.088\pm0.013$). 

\subsection*{Pre-outburst System Parameters} 
We compiled archival photometry obtained in deep quiescence before the 2019 outburst (Supplementary Table~\ref{tab:archive-phot}) and fitted the resulting spectral energy distribution (SED) to measure the quiescent temperature of the system's components: white dwarf, brown dwarf, and accretion disc. 

We computed a grid of white dwarf atmosphere models\cite{koester:2010} covering the range of $3,000-40,000$\,K in steps of 250\,K, assuming the metal abundances obtained from the COS observations (see Metal Abundances) and a $\log(g)_{\rm wd,cos}=7.66$ (see White Dwarf Atmospheric Parameters).

We approximated the disc emission using an isothermal and isobaric pure-hydrogen slab model\cite{gaensicke:1997,gaensicke:1999}, with the temperature covering a range of $4,500-9,500$ \,K in steps of 500\,K. We assumed a tidal truncation limit to estimate the maximum disc radius\cite{neustroev:2020}:
\begin{equation}
R_\mathrm{disc,tidal}=a(0.353+2.71\mathrm{e}^{-3.045\,q})=0.267\pm0.005\, R_{\odot}
\label{eq:tidal_radius}
\end{equation}
Taking the estimate for the mass ratio\cite{tampo:2020} of $q=0.088 \pm 0.013$ (see Mass Function Calculation); and calculating the orbital separation $a=0.48\pm0.01$\,$\mathrm{R_{\odot}}$ with Kepler's third law and the orbital period of $P_{\rm orb}=77.01\pm0.02$\,min\cite{neustroev:2019}. Then, assuming a Roche lobe filling donor star and the values of $a$ and $q$ above-mentioned returns a donor radius\cite{eggleton:1983}: 
\begin{equation}
R_{\mathrm{bd}}=\frac{0.49\,a\,q^{2/3}}{0.6q^{2/3}+\ln(1+q^{1/3})}=0.095\pm0.004\,\mathrm{R_{\odot}}
\label{eq:roche_radius}
\end{equation}
Combining $q=0.088 \pm 0.013$\cite{tampo:2020} and the average white dwarf mass obtained from our spectral fit, $M_{\rm wd,cos,avg}=0.47\pm0.01\,\mathrm{M_{\odot}}$, we determined a donor mass of $M_{\rm bd}=0.041\pm0.007\,\mathrm{M_{\odot}}$. With the $1\sigma$ uncertainty being a simple propagation of errors from the white dwarf mass and mass ratio. Subsequently, ${M_{\mathrm{bd}}}$ and ${R_{\mathrm{bd}}}$ yield a surface gravity of the donor of log($\mathrm{g[cm\,s^{-2}]})=5.1\pm0.1$. Thus,
 we retrieved a grid of \textsc{bt-dusty}\cite{Allard:2012} models for late-type stars from the Theoretical Spectra Web Server, with $Z=Z_{\odot}$ and $\logg = 5$. The brown dwarf temperature extended a range of $1,000-3,600$\,K in steps of 100\,K. 

The model flux at the stellar surface, $F_{\rm x,model}$, of each component were scaled according to the equation:
\begin{equation}
F_{\rm x,obs} = F_{\rm x,model} \times\left(\frac{ R_{\rm x}}{d}\right)^2
\label{eq:scaling_func}
\end{equation}
Where $F_{\rm x,obs}$ would be the observed flux, whereby $x$ represents a placeholder for each of the components (white dwarf, brown dwarf and disc); $d=108\pm0.7\,\mathrm{pc}$ is the distance from the system\cite{gaia:2021} and $R_{\rm x}$ corresponds to the radius of each component. The radius of the disc was fixed to $R_{\rm disc}=0.267\pm0.005\,{\rm R_{\odot}}$ (Equation\,{\ref{eq:tidal_radius}}) and the radius of the brown dwarf to $R_{\rm bd}=0.095\pm0.004\,{\rm R_{\odot}}$ (Equation\,{\ref{eq:roche_radius}}). In the case of the white dwarf its radius, $R_{\mathrm{wd}}=0.0152\pm0.0003\,\mathrm{R_{\odot}}$, was estimated iteratively: (1) we started by adopting the spectroscopic measurements of $T_{\mathrm{eff,wd, cos}}$ and ${\rm log(g)_{\rm wd,cos}}$ obtained from the fit to the COS spectroscopy, and $R_{\mathrm{wd,cos}}$ computed from these parameters and the La Plata mass-radius relationship\cite{Althaus_2013, Camisassa_2016, Camisassa_2017, Camisassa_2019}, i.e. the configuration of the white dwarf heated and slightly puffed-up during the dwarf nova outburst (see White Dwarf Atmospheric Parameters). (2) We performed the fit to the pre-outburst data using a Markov chain Monte Carlo
(MCMC) implementation\cite{foreman:2013}. Fixing the radius, we fitted the photometric pre-outburst SED scaled to the \textit{Gaia} parallax, using white dwarf models with \logg\ fixed ( $\log(g)_{\rm wd,cos}=7.66$), while the effective temperature of the three components were left as free parameters, as well as the gas pressure and density of the disc. Thus, we computed the synthetic photometry of our models accounting for the contribution of the three components across the bandpasses listed in Supplementary Table\,\ref{tab:archive-phot}. (3) With the resulting white dwarf quiescent effective temperature ($T_{\mathrm{eff,wd,q}}$) and the spectroscopically determined mass, we again used the mass-radius relationship to obtain a new iteration of the radius. We repeated steps (2) and (3) until the white dwarf radius converged to the value above-mentioned. Finally, to account for systematic uncertainties on the temperatures, we resampled the set of filters using the Bootstrap technique. We then selected the weighted average as our central value, and the standard deviation of the distribution as the 1$\sigma$ error. 

The combined best-fit model, as well as those of its three components, are plotted in Fig.~\ref{fig:SED}, and the parameters of the fit are listed in Supplementary Table~\ref{tab:SED}. In particular, the fit yielded a white dwarf quiescent temperature of $T_{\rm eff,wd,q}=6,954\pm654\,\mathrm{K}$ and a donor effective temperature of $T_{\rm eff,bd,q}=1,351\pm 114\, \mathrm{K}$. Our MESA simulations (see Exploring Evolutionary Channels with MESA and Table\,\ref{tab:modelling}) show these temperatures can be reproduced within 1$\sigma$ assuming a brown dwarf plus white dwarf progenitor. In contrast, the period bouncer scenario requires over a 5$\sigma$ margin to match the temperatures.

\subsection*{Exploring Evolutionary Channels with MESA}

Given the parameters of \obj\ (Table\,\ref{tab:atm-param} and Supplementary Table\,\ref{tab:SED}), it could either be a period bouncer (i.e. descendant of a cataclysmic variable with a main-sequence donor star that eventually transitioned to a brown dwarf) or a descendant of a detached brown dwarf plus white dwarf binary (i.e. the donor star was already a brown dwarf at the onset of mass transfer). We therefore tested both formation pathways and searched for reasonable models that can explain the observed properties of \obj.

We used version r15140 of the Modules for Experiments in Stellar Astrophysics (MESA) code \cite{Paxton2011, Paxton2013, Paxton2015, Paxton2018, Paxton2019, Jermyn2023} to calculate the binary evolution of \obj\ from the moment it left the common-envelope onwards. The MESA equation of state is a blend of the OPAL\cite{Rogers2002}, SCVH\cite{Saumon1995}, PTEH\cite{Pols1995}, HELM\cite{Timmes2000}, PC\cite{Potekhin2010}, and Skye\cite{Jermyn2021} equations of state. Nuclear reaction rates are a combination of rates from NACRE\cite{Angulo1999}, JINA REACLIB\cite{Cyburt2010}, plus additional tabulated weak reaction rates\cite{Fuller1985,Oda1994,Langanke2000}. Screening is included\cite{Chugunov2007} as well as thermal neutrino loss\cite{Itoh1996} and electron conduction opacities\cite{Cassisi2007}. Radiative opacities are primarily from OPAL\cite{Iglesias1993,Iglesias1996} and, for low temperatures, we adopted the two available opacity tables\cite{Ferguson2005,Freedman2008,Freedman2014}, which cover sufficiently low temperatures (down to ${\sim1,000}$~K). The Roche lobe radius is computed using Eggleton's fit\cite{eggleton:1983} and the mass transfer rates are determined assuming the atmospheric Roche-lobe overflow model\cite{Ritter1988}.

We adopted two values for the metallicity ${Z=0.02, 0.01}$, which are consistent with the location of \obj\ in the solar neighbourhood. The assumption of solar-like composition is further supported by the fact that the space velocity of \obj\ is consistent with thin-disc kinematics. (See Radial Velocity Analysis of the White Dwarf). . \par 
We used several schemes to calculate the outer boundary conditions of the atmosphere\cite{Paxton2011}: the grey Eddington $T(\tau)$ relation using either a uniform opacity that is iterated to be consistent with the final surface temperature and pressure at the base of the atmosphere or a varying opacity consistent with the local temperature and pressure throughout the atmosphere; as well as non-grey model atmosphere tables, which determine the surface temperature and pressure at the surface optical depth of $100$.

We included orbital angular momentum loss due to gravitational radiation ($\dot{J}_{\rm GR}$), following the standard prescription of emission of gravitational waves. We also allowed the binary to lose additional angular momentum during the evolution, either with consequential angular momentum loss and/or residual magnetic braking. More specifically, we adopted the following schemes for the extra angular momentum loss (i.e. in addition to gravitational radiation): 
\begin{enumerate}
\item no extra angular momentum loss, i.e. $\dot{J}_{\rm orb}=\dot{J}_{\rm GR}$; 

\item including empirical consequential angular momentum loss model\cite{schreiber:2016}, i.e. $\dot{J}_{\rm CAML} =  \nu \, \left( \, M_{\rm wd}/{\rm M}_\odot \, \right)^{-1} \, J \, \left( \, \dot{M}_2 / M_2 \, \right)$, where $\nu$ varies from $0.05$ to $0.40$, in steps of $0.05$. So, $\dot{J}_{\rm orb}=\dot{J}_{\rm GR}+\dot{J}_{\rm CAML}$;

\item including residual magnetic braking\cite{knigge:2011} in the form $\dot{J}_{\rm res} \ = \ \eta \, \dot{J}_{\rm GR}$, where $\eta=0.5,1.0,1.5,2.0,2.5$. So, $\dot{J}_{\rm orb}=\dot{J}_{\rm GR}+\dot{J}_{\rm res}$;

\item including a combination of empirical consequential angular momentum loss and residual magnetic braking. So, $\dot{J}_{\rm orb}=\dot{J}_{\rm GR}+\dot{J}_{\rm CAML}+\dot{J}_{\rm res}$.
\end{enumerate}

Given that the white dwarf mass of $0.47$~\Msun, measured from our analysis of the COS data (see White Dwarf \textbf{Atmospheric} Parameters), is comparable to the masses of canonical hot subdwarf B stars\cite{H2026}, it is very likely that the stellar remnant just after common-envelope evolution first became a hot subdwarf B star before finally evolving into a hybrid white dwarf, with a helium-rich envelope of a few percent\cite{IT1985}, after ${\sim100}$\,Myr.
Therefore, the direct progenitors of \obj~ in both scenarios are close, detached post-common-envelope binaries hosting hot subdwarf B stars with either brown dwarf or late M dwarf companions, and the hot subdwarf B stars in these binaries later evolved to hybrid white dwarfs before the onset of mass transfer.
Examples of such systems with late M dwarfs include RR~Caeli\cite{Maxted_2007}, hosting a white dwarf; and ASAS~102322--3737.0\cite{Schaffenroth_2013}, hosting a hot subdwarf B star. While examples with brown dwarfs include EPIC212235321\cite{Casewell_2018}, hosting a white dwarf; and SDSS~J162256.66+473051.1\cite{Schaffenroth_2014}, hosting a hot subdwarf B star.
This means the progenitor of \obj~ survived common-envelope evolution by successfully ejecting the envelope, irrespective of the assumed scenario.

We assumed that the white dwarf experiences nova eruptions, resulting in the ejection of all the mass accreted from the companion. This implies that the white dwarf mass after common-envelope evolution is $0.47$~\Msun, i.e. the mass measured from our analysis of the COS data (see White Dwarf Atmospheric Parameters). We computed the white dwarf properties (e.g. effective temperature and radius) with a linear interpolating/extrapolation scheme, using the La Plata tracks\cite{Althaus_2013,Camisassa_2016,Camisassa_2017,Camisassa_2019}. To estimate the white dwarf accretion luminosity, we adopted the compressional heating model\cite{townsley:2009}, that is,
\begin{equation}
\frac{L_{\rm wd}}{{\rm L}_\odot}  = 0.006\,
\left(\, 
  \frac{\langle \dot{M} \rangle}{10^{-10}\,\mathrm{M_\odot}\,\mathrm{yr^{-1}}} \,
\right)
\left(\, \frac{M_{\rm wd}}{0.9\,\mathrm{M_\odot}} \,
\right)^{0.4}
\label{Eq:WDTeff}
\end{equation}
where $L_{\rm wd}$ is the white dwarf luminosity and ${\langle \dot{M} \rangle}$ is the secular mean of the mass transfer rate. With the white dwarf luminosity and white dwarf mass, we then determine the other relevant system parameters from the white dwarf tracks. 

With the above setup, we computed grids of MESA evolution tracks and compared those with the observed properties of \obj\ (Table\,\ref{tab:modelling}). We iterated this approach, refining the grid boundaries to converge on the final set of best-fit parameters for the two evolutionary channels. In both channels, we stop the evolution when one of the following conditions is satisfied: (i) the mass transfer rate gets higher than $10^{-4}$\,\Msunyr, so that the mass transfer is considered dynamically unstable or (ii) the mass of the donor star drops to $0.03$\,\Msun. This allows our simulations to cover the range of the measured orbital period ($\simeq77$\,min) and donor mass ($\simeq0.04$\,\Msun). The parameters of the best-fitting models for each channel are provided in Table~\ref{tab:modelling}. 

\textbf{\obj\ as a period bouncer.} In the period bouncer scenario, the mass transfer would most likely become dynamically unstable for a cataclysmic variable hosting initially a main-sequence having a radiative core, given the low mass of the white dwarf\cite{schreiber:2016}. We therefore should only consider systems with fully convective main-sequence donors at the onset of mass transfer (i.e. with donor stars having initially masses ${\leq0.3}$\,\Msun). For this reason, we chose the mass of the companion of the white dwarf just after common-envelope evolution to be $0.2$\,\Msun. Although we did not adopt other masses, the evolutionary sequences would all converge to the same track because of their dependence on the angular momentum loss recipes we adopted. The initial orbital period of the detached white dwarf plus main-sequence companion, i.e. after leaving the common envelope, is assumed to be $0.1$\,d. We did not take into account pre-common-envelope evolution or different orbital periods because the investigated donor masses are too low, with evolutionary timescales much longer than the Milky Way age. Finally, we also considered in the fitting scheme as a constraint the orbital period minimum (${75-85}$\,min), which is one of the strongest observational constraints on cataclysmic variables\cite{gaensicke:2009,mcallister:2019}. This means that the best-fitting evolutionary sequence is not allowed to reach an orbital period minimum that is shorter than $75$\,min or longer than $85$\,min.

Assuming \obj\ is a period bouncer, the best-fitting model is achieved with $\dot{J}_{\rm orb}=\dot{J}_{\rm GR}+\dot{J}_{\rm CAML}+\dot{J}_{\rm res}$, where  ${\nu=0.2}$ and ${\eta=2.0}$.
The angular momentum loss rates required to reproduce the orbital period minimum observed among the known cataclysmic variables, $P_\mathrm{orb,min}\approx76$\,min\cite{knigge:2006, gaensicke:2009}, vary from  $\dot{J}_{\rm orb}{\approx-2\times10^{34}}$\,dyn\,cm (close the onset of mass transfer) to ${\approx-7.5\times10^{33}}$\,dyn\,cm (at the orbital period minimum). Larger values of $\dot{J}_{\rm orb}$ will result in a period minimum that is longer than the observed value. At the observed orbital period of \obj,  $\dot{J}_{\rm orb}{\approx-5.5\times10^{33}}$\,dyn\,cm, which results in too much compressional heating, and in turn in an effective temperature of the white dwarf that exceeds the observed value by $\simeq3000$\,K. Equally, the brown dwarf mass, its effective temperature, and its radius are much larger than observed in this evolutionary channel (see Fig.\,\ref{fig:MESA_tracks} and Table\,\ref{tab:modelling}). The reason for that discrepancy is that the brown dwarf properties at the transition from a main-sequence star to a brown dwarf are entirely constrained by the angular momentum loss rates. 

\textbf{\obj\ born with a brown dwarf donor.} For the scenario where the progenitor is a detached brown dwarf plus white dwarf binary, we need to first create brown dwarf models. We created brown dwarfs and stopped the evolution when they were still hot, having an age of $\simeq200$\,Myr. For the initial mass of the brown dwarf we assumed $0.06$\,\Msun\ (note that the mass of the brown dwarf is not affected by the evolution prior to and through the common envelope). This choice does not affect our results because we would have achieved fits of the same quality for other masses. In addition, our brown dwarf models are consistent with published models\cite{Phillips_2020} (see Supp.~Fig.~\ref{fig:compBDmodels}). We set the orbital period just after common-envelope evolution to values from $0.07$ to $0.14$\,d, in steps of $0.01$\,d. As the brown dwarf cools and shrinks with time, we had to select different initial post-common-envelope orbital periods so that the onset of mass transfer occurs at different brown dwarf ages, i.e. for different effective temperatures and radii. Within this evolutionary channel, all observed parameters can be reasonably well explained for an angular momentum loss rate of ${\approx-10^{33}}$\,dyn\,cm at the observed orbital period (see Fig.\,\ref{fig:MESA_tracks} and Table\,\ref{tab:modelling}). The success of this channel can be attributed to the onset of mass transfer occurring with a brown dwarf companion, which can occur when the brown dwarf effective temperature is low enough and its radius is correspondingly small.

Given the outcomes of our MESA simulations, we conclude that the observed properties of \obj\ cannot be adequately reproduced by an origin with a main-sequence star that has been stripped down to a brown dwarf mass, but that instead the system was likely born with a brown-dwarf companion. 

\clearpage

\centerline{\Large\textbf{Supplementary Information}}

\begin{suppfigure*}[ht]
\centering
\includegraphics[width=\hsize]{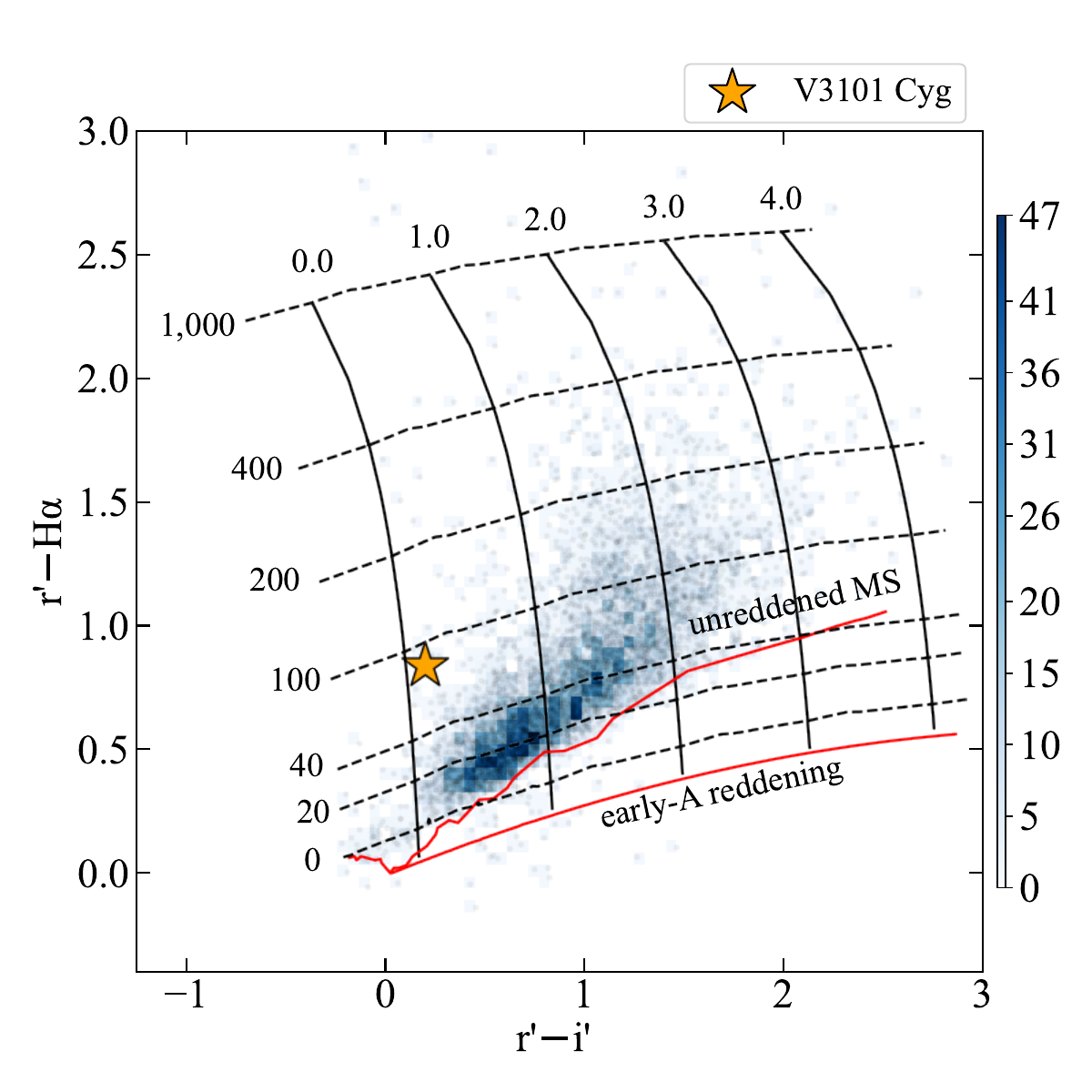}
\caption{\justifying {\bf IPHAS colour-colour diagram}, showing a distribution of strong H$\alpha$ emitter candidates. The star symbol represents the position of \obj.  Each source's position on the colour–colour diagram is determined by its H$\alpha$ equivalent width and the shape of its continuum spectral energy distribution. The contrast scale on the right side indicates the number of emitters in each grid square. The expected locations of unreddened main-sequence stars and the reddening track of an early A star are also shown in solid red lines. The unreddened main-sequence track represents the upper bound of the main sequence locus, over which the H$\alpha$ emitters were selected.\cite{drew:2005,witham:2006,witham:2008}. The dashed lines show the constant H$\alpha$ equivalent width (in \AA) for early-type stars. These were taken from the literature\cite{drew:2005,witham:2006,witham:2008}, whereby they were calculated by computing power-law SEDs with $F_\lambda\propto\lambda^{-2.3}$ (for an optically thick accretion disc), adding H$\alpha$ lines with the corresponding equivalent width\cite{witham:2006}, and then calculating the reddening tracks of the resulting model spectra. The solid vertical lines indicate increasing H$\alpha$ emission for the model SED at fixed reddenings (specified across the top as $E(B-V)$).}
\label{fig:iphas}
\end{suppfigure*}

\begin{suppfigure*}[ht]
\centering
\includegraphics[width=\hsize]{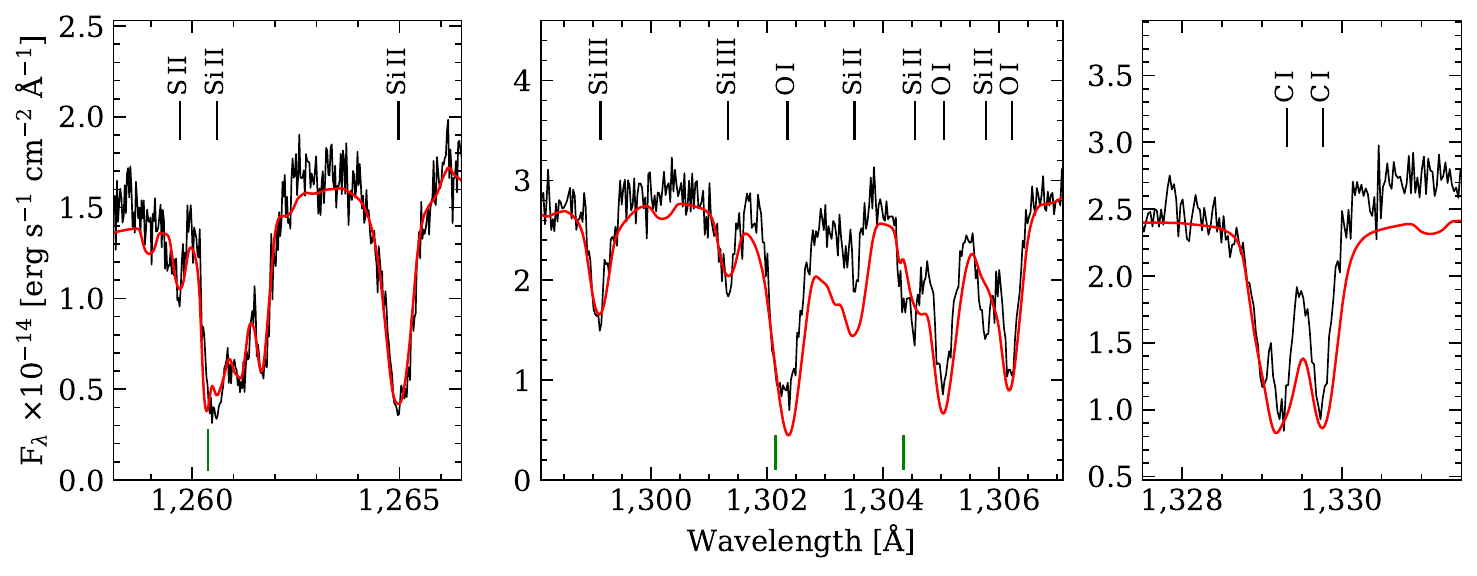}
\caption{\textbf{Elemental Abundances from COS spectra}: COS spectra (Visit 1 for example) are shown in black while the white dwarf synthetic spectra for a hydrogen-dominant atmosphere corresponding to the best-fit abundances (Supplementary Table\,\ref{tab:metal-param}) are shown in red. The strong absorption features of Si\,\textsc{ii}, O\,\textsc{i} and C\,\textsc{i} are indicated by the solid black lines above the spectra, while those arising from the interstellar medium are indicated by solid green lines below the spectra.}
\label{fig:cos_metal_fit}
\end{suppfigure*}

\begin{suppfigure*}[ht]
\centering
\includegraphics[width=\hsize]{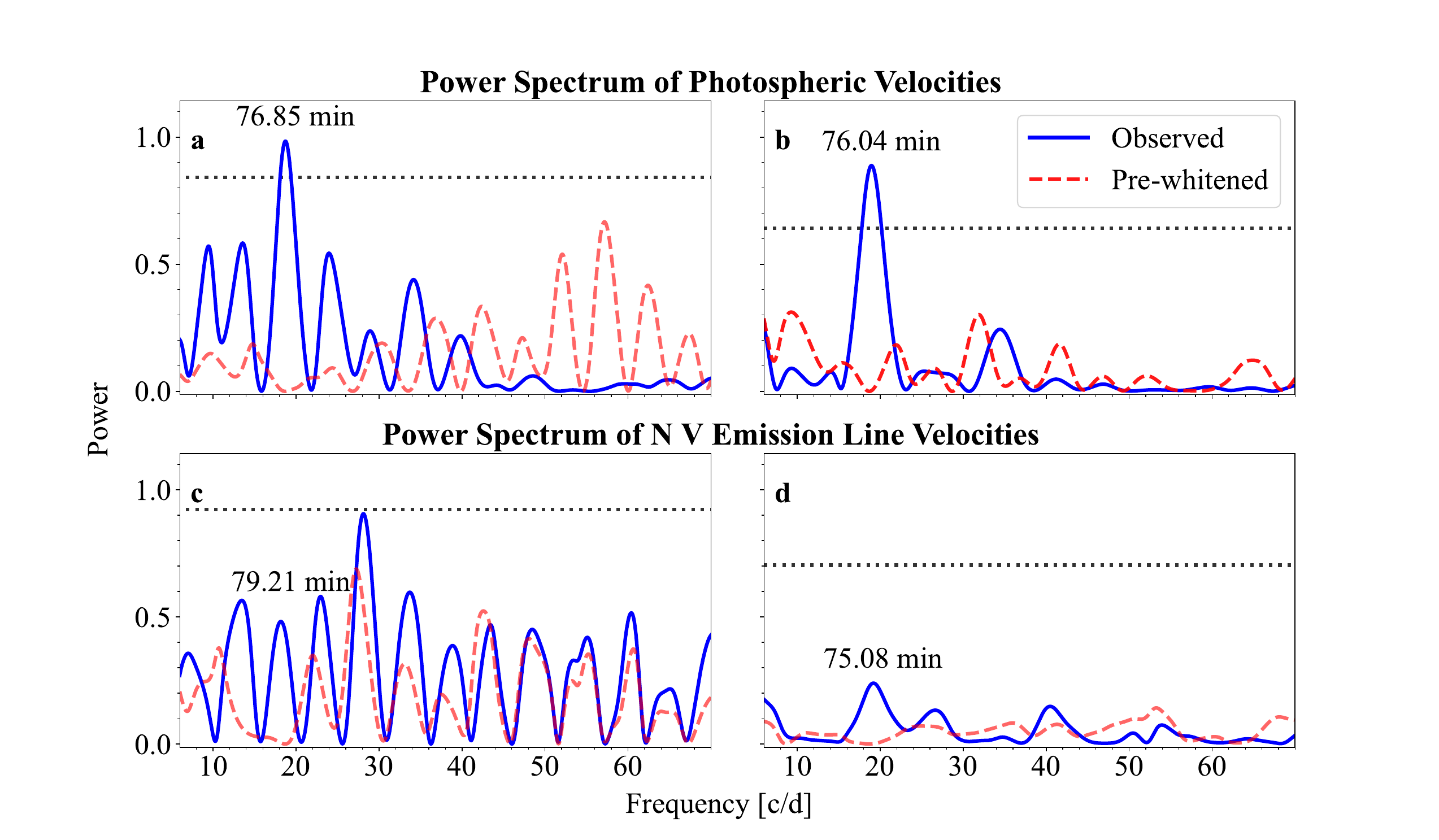}
\caption{\justifying {\bf Lomb-Scargle periodograms of the radial velocities.} The measured radial velocities (in blue) obtained from the white dwarf fit of the first (a) and second visit (b) show a clear peak at a period consistent with the expected orbital period. The N\,\textsc{v} periodograms (c and d for the first and second visit, respectively) do not show any significant signal. The periodograms re-computed after pre-whitening the orbital period $77.07\pm0.02$\,min (in dashed red) do not show any signal exceeding the 99 percent significance threshold (horizontal dotted black line). }
\label{fig:periodograms}
\end{suppfigure*}

\begin{suppfigure*}[ht]
\centering
\includegraphics[width=\hsize]{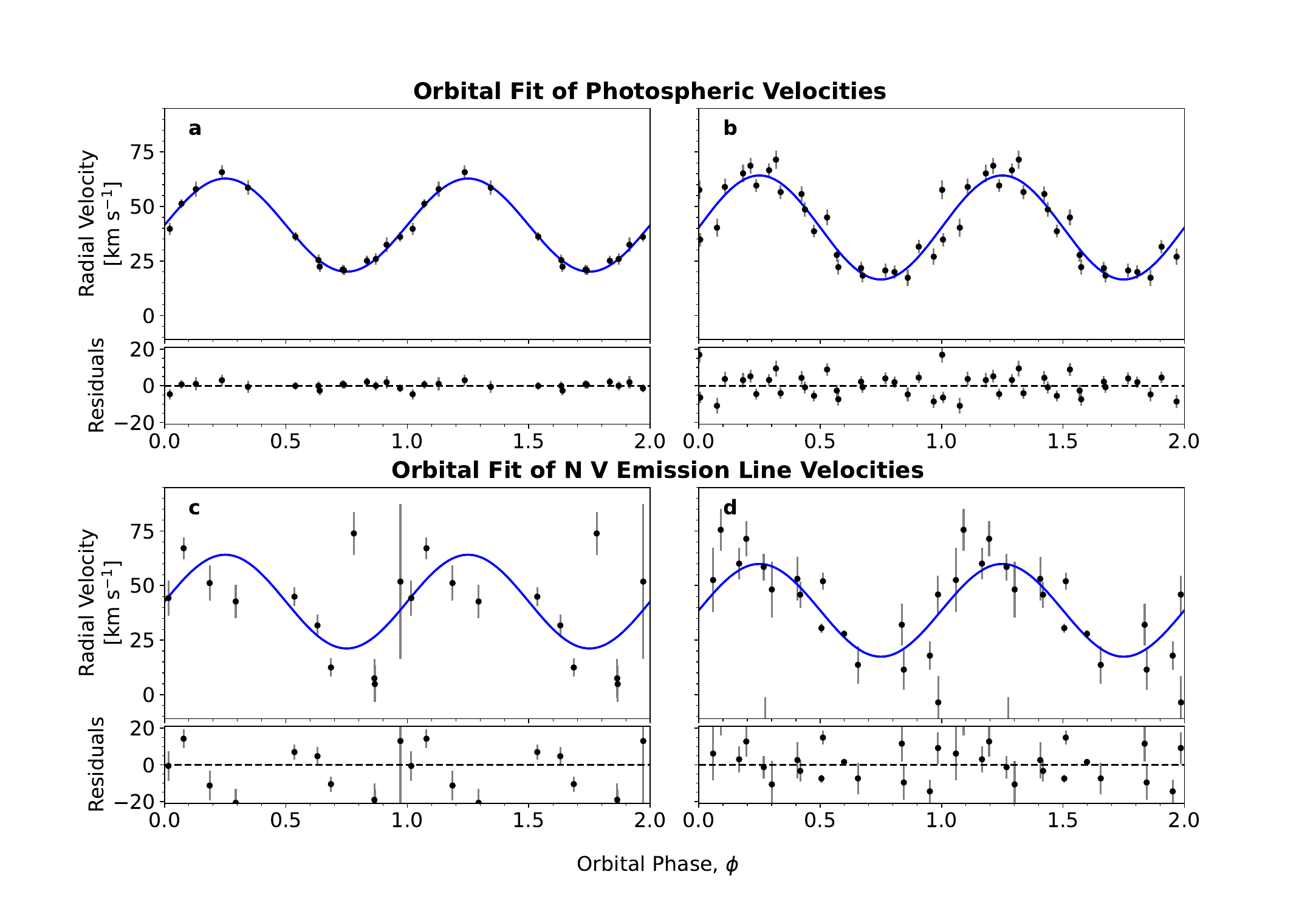}
\caption{\justifying  {\bf Orbital Fit} The radial velocities obtained from the
best fit to white dwarf for the first (a) and second (b) visit show a clear sinusoidal behaviour when folded by the $77.07\pm0.02$\,min period. Those obtained from the N\,\textsc{v} emission show more scatter (c and d for the first and second visit, respectively), but folding by the $77.07\pm0.02$\,min period yields consistent orbital parameters to those of the white dwarf. The data were repeated for a second orbital
cycle for visualisation purposes.}
\label{fig:orbital_fits}
\end{suppfigure*}

\begin{suppfigure*}[ht]
\centering
\includegraphics[width=\hsize,trim={.5cm 0 0 .5cm},clip]{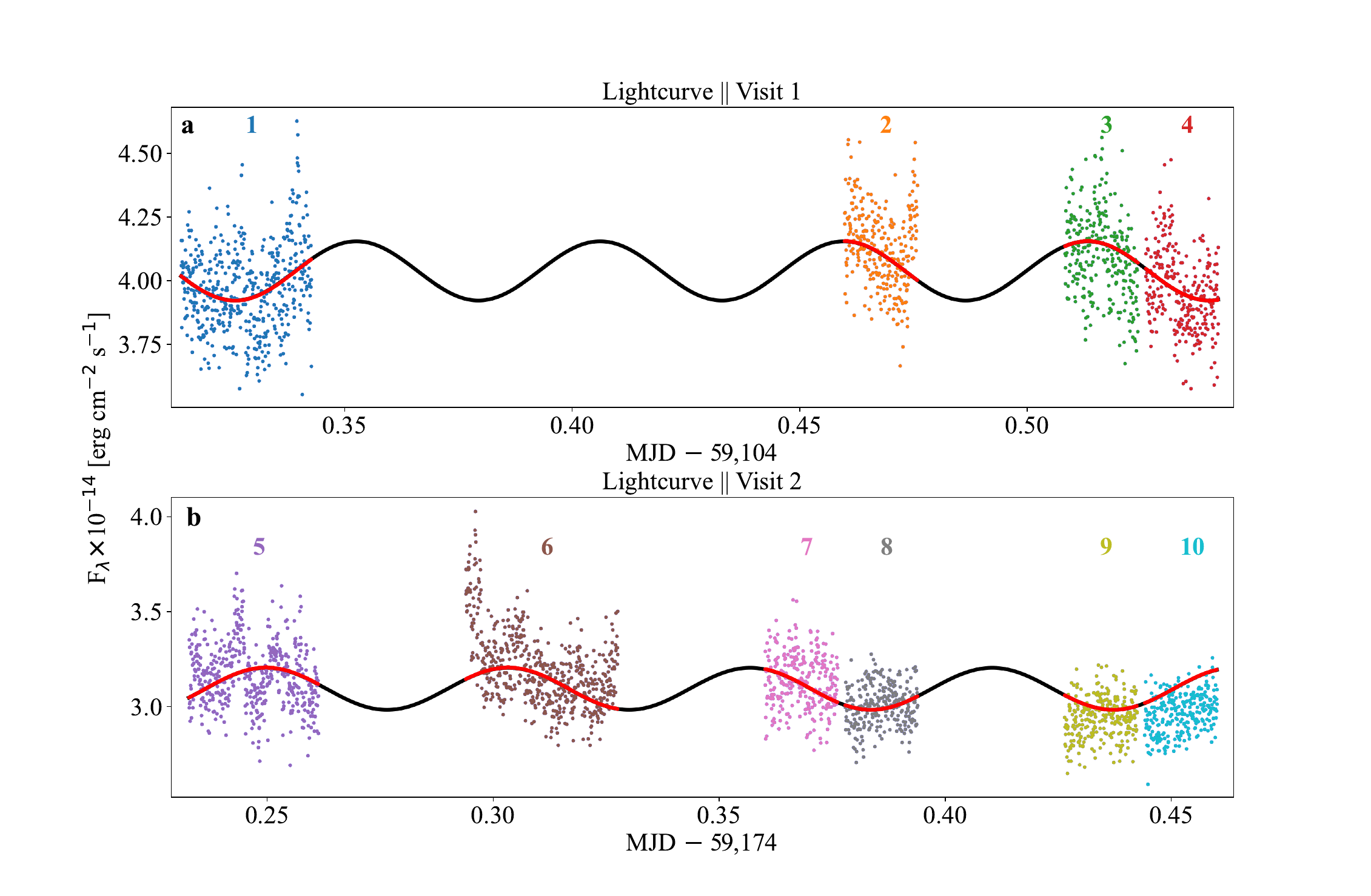}
\caption{\justifying  {\bf Far Ultraviolet Lightcurve of \obj.} It was computed from the \textit{HST} observations taken on \textsc{time-tag} mode. Overall, the lightcurve shows a weak sinusoidal modulation consistent with the orbital period (black). The photometric variability at the orbital period plus the window function is plotted in red. The lightcurve of each COS exposure is numbered as in Supplementary Table~\ref{tab:obs} and plotted in different colours for visual aid. Note that the scale of the time axis is different for each visit. It can be observed that the flux decreased for the second visit, as expected from the progressive cooling of the white dwarf.}
\label{fig:lightcurve}
\end{suppfigure*}

\begin{suppfigure*}[ht]
\centering
\includegraphics[width=\hsize]{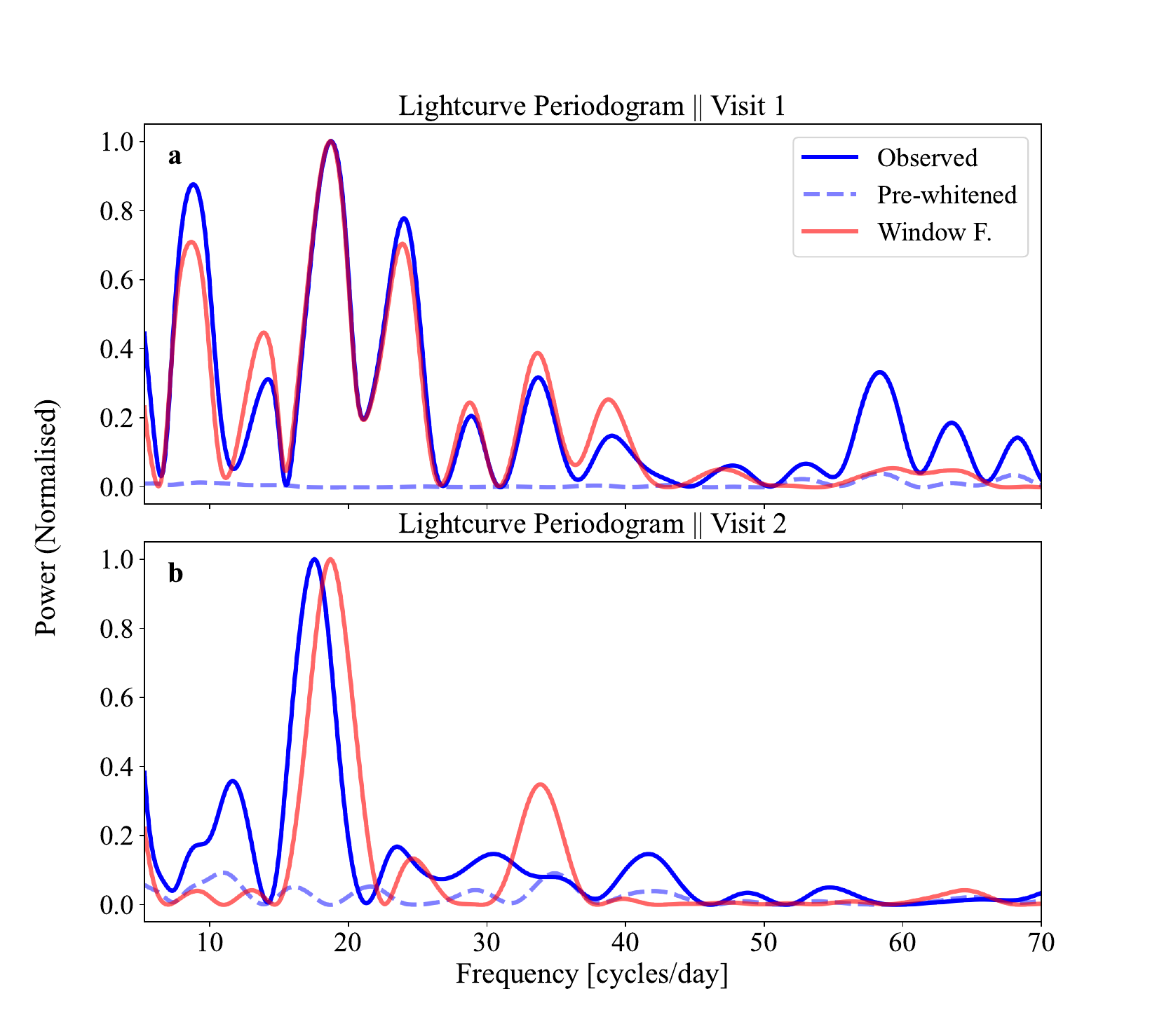}
\caption{\justifying {\bf Lomb-Scargle periodogram of the Lightcurve.} The lightcurve periodogram (solid blue) shows a complex structure, which overlaps with the periodogram of an interpolated sine wave (solid red) having the true orbital period ($77.07\pm0.02$\,min). The periodogram of the pre-whitened lightcurve (dashed blue), after subtracting a signal corresponding to the orbital period, shows no additional signals. The power spectra were normalised for comparison.}
\label{fig:lc_periodogram}
\end{suppfigure*}

\begin{suppfigure*}[ht]
\centering
\includegraphics[width=\hsize]{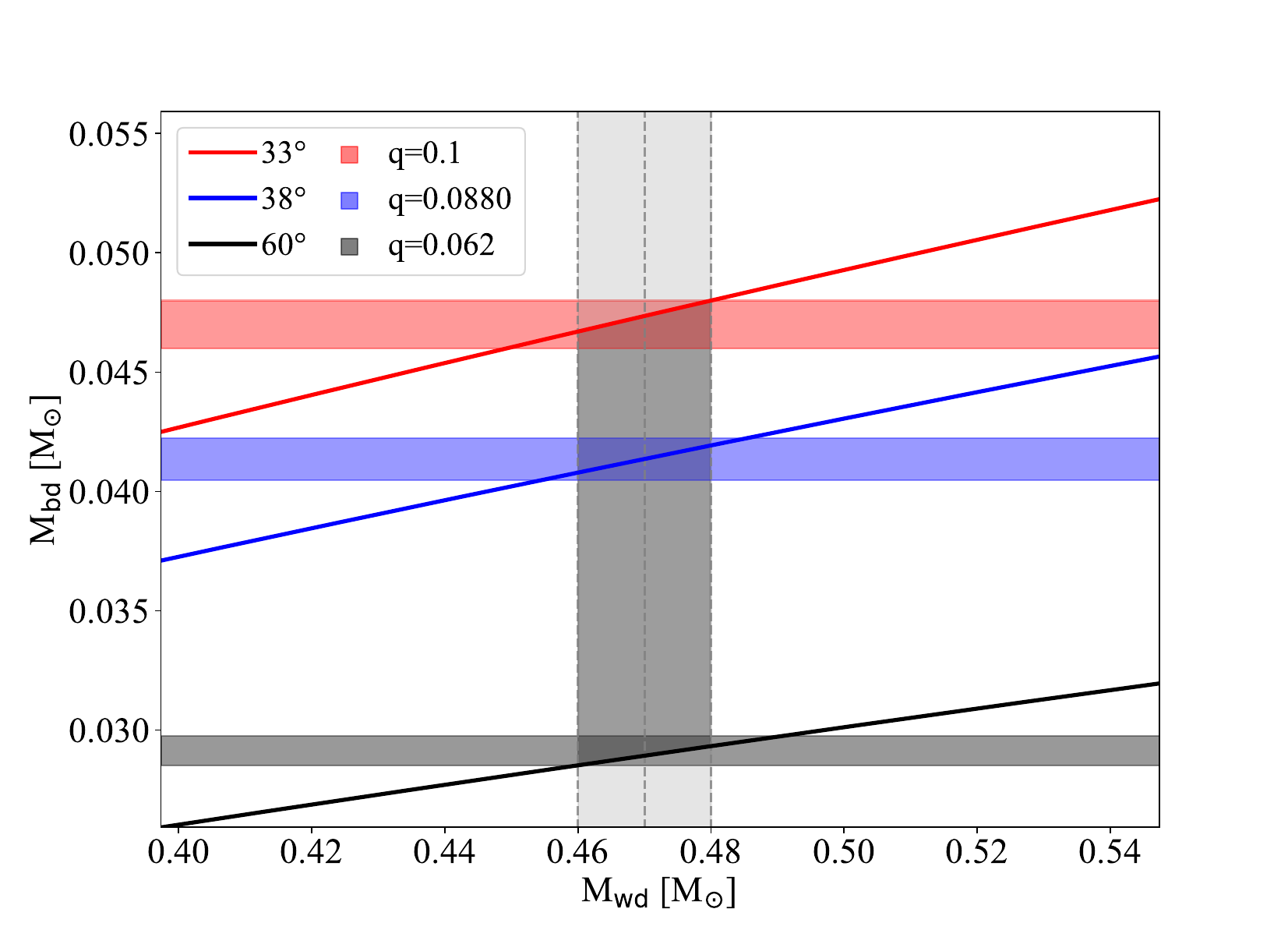}
\caption{\justifying {\bf Inclination constraint from the mass function}. Solving the mass function -- assuming the measured white dwarf mass of $0.47\pm0.01\,{\rm M_{\odot}}$ (gray region) and the range of mass ratio values reported in the literature -- constrains the inclination range between $33^{\circ}$ for $q=0.1$ (red), and $60^{\circ}$ for $q=0.062$ (black). Our selected mass ratio $q=0.088\pm0.013$ (blue) results in an inclination of $38\pm 8^{\circ}$. The dark gray shaded region shows the mass parameter space allowed by the inclination and mass constraints.}
\label{fig:inclination_mass_function}
\end{suppfigure*}

\begin{suppfigure*}[ht]
\centering
\includegraphics[width=\hsize]{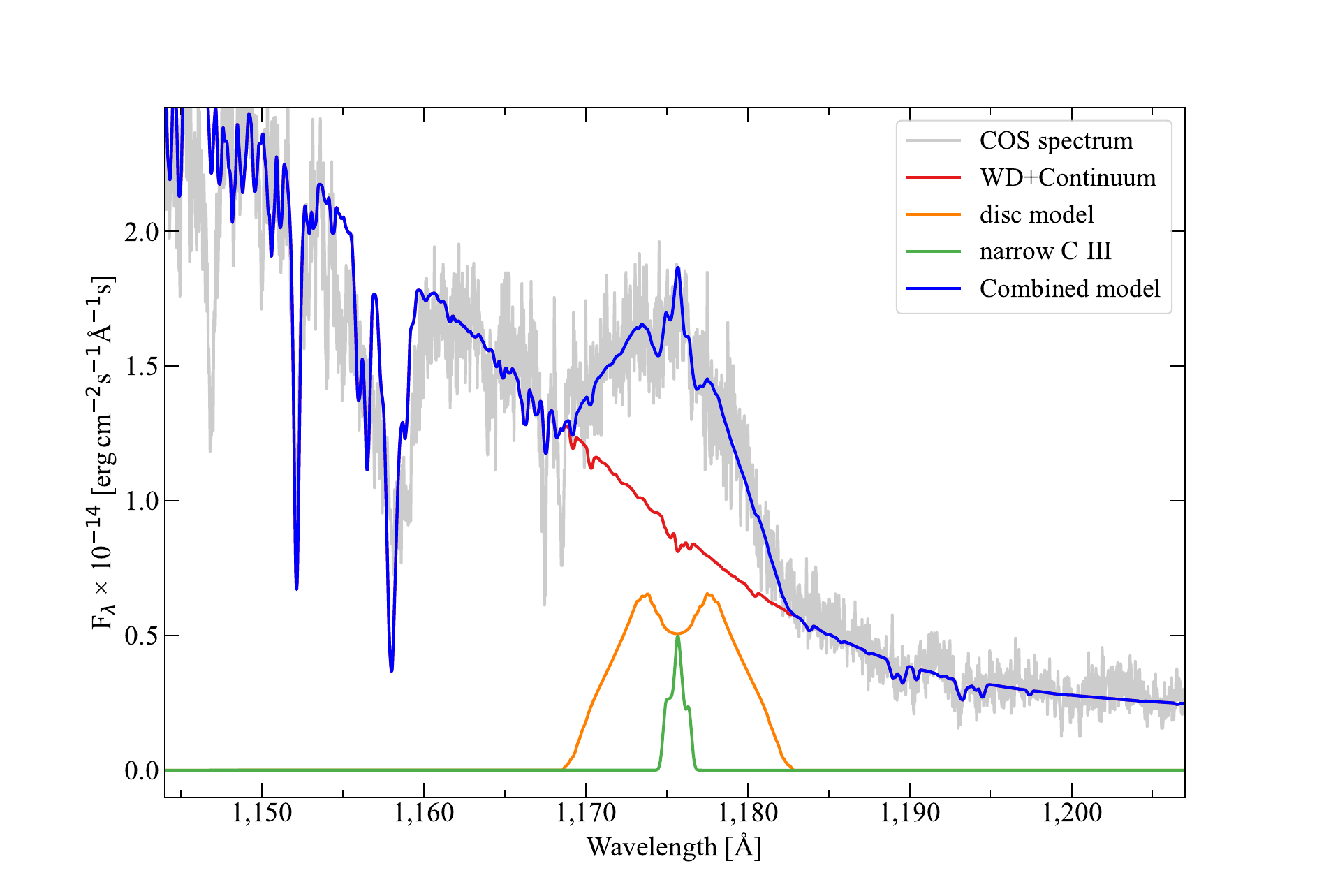}
\caption{\justifying {\bf Model of the C\,\textsc{iii} emission line}. The C\,\textsc{iii} emission line observed in the COS spectrum of \obj\ (gray) can be reproduced by the sum (blue) of the best-fit white dwarf model  plus the ``second component'' detected in the core of Ly$\alpha$ (red), a broad emission line arising from the accretion disc (orange), and a narrow emission line originating on the white dwarf (green), analogous to the sharp N\,\textsc{v} emission lines. This model suggests an inclination of $i=42.5\pm2.5^\circ$.}
\label{fig:ciii_fit}
\end{suppfigure*}

\begin{suppfigure*}[ht]
\centering
\includegraphics[width=0.85\linewidth]{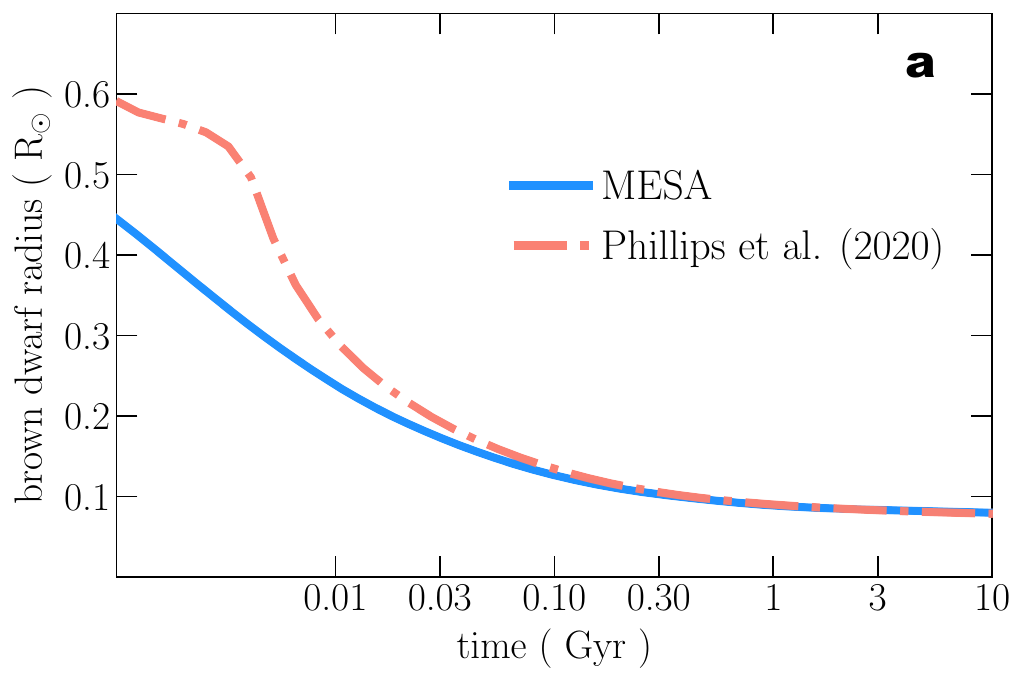}
\includegraphics[width=0.85\linewidth]{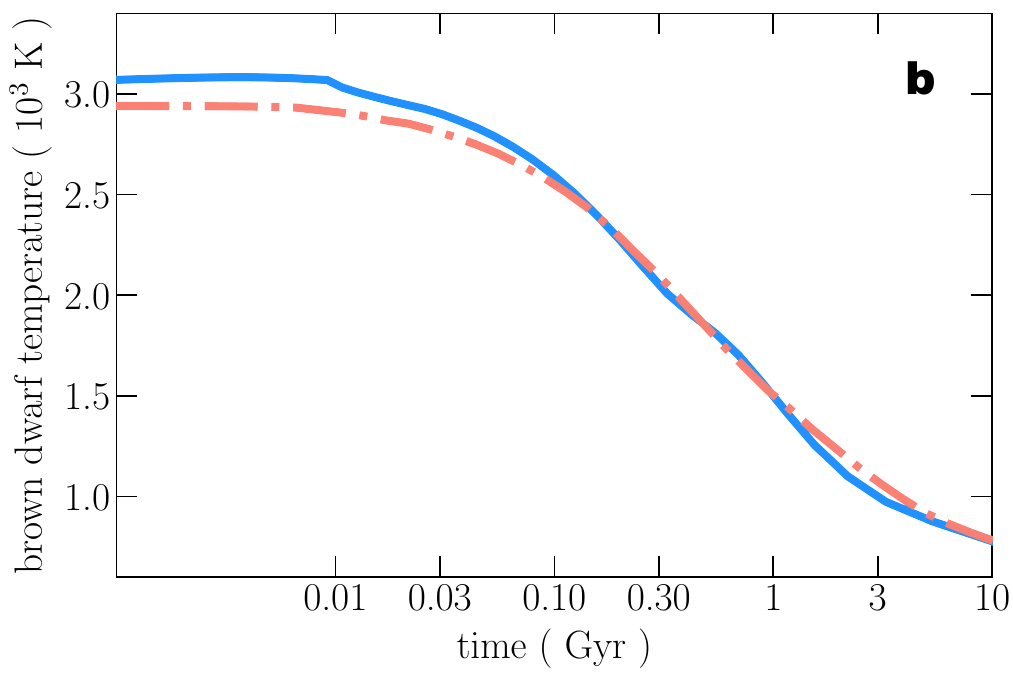}
\caption{\justifying {\bf Comparison of brown dwarf models.} Evolution with time of the radius (\textbf{a}) and effective temperature (\textbf{b}) of a brown dwarf of mass $0.05$\,\Msun. We compare a model obtained with the MESA code with a published model\cite{Phillips_2020}. Predicted properties of both models agree reasonably well, except at ages shorter than ${\sim100}$\,Myr.}
\label{fig:compBDmodels}
\end{suppfigure*}

\clearpage

\begin{suptable}[ht]
  \begin{centering}
    \caption{Log of the \textit{HST} COS observations of \obj, taken in \textsc{time-tag} mode with the G130M grating.}
  
\setlength\tabcolsep{10.0pt}
\renewcommand{\arraystretch}{1.5} 
  \begin{tabular}{lccccccc}

 \hline
&Exposure &Date & Time& MJD & Exp. &  Central  & FP \\ 
&       & & (start)    & (start)  &time [s] &Wavelength\,[\AA] &POS\\ 
 \hline
1 & le8z01eiq & 2020-09-12 & 07:32:09 & 59,104.31400248 & 2,480 & 1,291 & 3\\ 
2 & le8z01eoq & 2020-09-12 & 11:02:01 & 59,104.45974322 & 1,386 & 1,222 & 2\\ 
3 & le8z01eqq & 2020-09-12 & 12:11:45 & 59,104.50816915 & 1,390 & 1,222 & 3\\ 
4 & le8z01esq & 2020-09-12 & 12:37:18 & 59,104.52591211 & 1,386 & 1,222 & 4\\ 
5 & le8z04o2q & 2020-11-21 & 05:34:56 & 59,174.23260211 & 2,480 & 1,291 & 3\\ 
6 & le8z04o4q & 2020-11-21 & 07:03:01 & 59,174.293771 & 2,919 & 1,291 & 4\\ 
7 & le8z04o6q & 2020-11-21 & 08:38:22 & 59,174.35998618 & 1,390 & 1,222 & 1\\ 
8 & le8z04o8q & 2020-11-21 & 09:03:55 & 59,174.37772952 & 1,386 & 1,222 & 2\\ 
9 & le8z04oaq & 2020-11-21 & 10:13:45 & 59,174.4262247 & 1,390 & 1,222 & 3\\ 
10 & le8z04ocq & 2020-11-21 & 10:39:18 & 59,174.44396766 & 1,386 & 1,222 & 4\\ 
\hline
\end{tabular}

  \label{tab:obs}
  \end{centering}
\end{suptable}

\begin{suptable}[ht]
\centering
\caption{Element photospheric abundances derived from spectroscopic fit to COS spectra.} 
\label{tab:metal-param}
\setlength\tabcolsep{10.0pt}
\renewcommand{\arraystretch}{1.5} 
\begin{tabular}{lcc}
\hline
Element          &   log(Z/H)\\
\hline
 C  & $-4.10 \pm 0.10$ \\

 Si & $-5.10 \pm 0.12$ \\

 O  & $-3.41 \pm 0.10$ \\

Fe & $<-5.57 \pm 0.32$ \\

S  & $<-4.77 \pm 0.40$ \\
\hline

\end{tabular}
\end{suptable}

\begin{suptable}[ht]
\centering
\caption{Radial Velocity Parameters.}
\label{tab:orbital-params}
\setlength\tabcolsep{10.0pt}
\renewcommand{\arraystretch}{1.5}
\begin{tabular}{lcc|cc}
\hline
\multicolumn{1}{c}{} & \multicolumn{2}{c|}{\textbf{White Dwarf Fit}} & \multicolumn{2}{c}{\textbf{N\,\textsc{v} Lines}} \\
\multicolumn{1}{c}{} & Visit 1 & Visit 2 & Visit 1 & Visit 2 \\
\hline
$\gamma$ (km\,s$^{-1}$) & 41.44$\pm$0.63 &   40.35$\pm$1.31 & 42.66$\pm$5.96 & 38.67$\pm$3.33 \\[1ex]
$K_1$ (km\,s$^{-1}$) & 21.36$\pm$0.87 &  23.85$\pm$1.86 & 21.49$\pm$9.20 & 21.26$\pm$4.76 \\[1ex]
$\mathrm{MJD_{0}}$  &  59,104.321$\pm$0.001 &  59,174.242$\pm$0.001 & 59,104.327$\pm$0.003 & 59,174.247$\pm$0.002 \\[1ex]
$P_{\rm orb}$* (days) & 0.05352083 & 0.05352083 & 0.05352083 & 0.05352083 \\
\hline
\multicolumn{5}{l}{\footnotesize *Fixed} \\
\end{tabular}
\end{suptable}

\begin{suptable}[ht]
\centering
\caption{Archive Photometry used for the SED fit in ascending order of central effective wavelength.} 
\label{tab:archive-phot}
\setlength\tabcolsep{10.0pt}
\renewcommand{\arraystretch}{1.5} 
\begin{tabular}{lcccc}
\hline
Filter& Central WL & Flux & Error\\
\hline
PAN-STARRS $g$ & 4,810.16 & $2.42 \times 10^{-16}$&$8.06 \times 10^{-18}$\\
IPHAS ${\mathrm{H}\alpha}$ & 6,568.19 & $2.29 \times 10^{-16}$&$4.21 \times 10^{-18}$\\
PAN-STARRS $i$ & 7,503.03 & $1.02 \times 10^{-16}$&$1.67 \times 10^{-18}$\\
Pan-STARRS $z$ & 8,668.36 & $8.54 \times 10^{-17}$&$4.86 \times 10^{-18}$\\
Pan-STARRS $y$ & 9,613.60 & $6.71 \times 10^{-17}$&$1.44 \times 10^{-18}$\\
UKIDSS $H$ & 16,313.0 & $1.68 \times 10^{-17}$&$3.97 \times 10^{-19}$\\
UKIDSS $K$ & 22,010.0 & $7.91 \times 10^{-18}$&$4.23 \times 10^{-19}$\\
\hline
\end{tabular}
\end{suptable}

\begin{suptable}[ht]
\centering
\caption{Parameter Range and optimal values from SED fit.}

\setlength\tabcolsep{10.0pt}
\renewcommand{\arraystretch}{1.5} 
\label{tab:SED}
\begin{tabular}{lccc}
\hline
Component          &   Parameter &   Range     & Optimal\\ 
       &     &      &Value         \\
        \hline

  White dwarf       & $T_{\mathrm{eff,wd,q}}$\,[K]    &  3,000-40,000&$6,954\pm 654$         \\
  &    log($g)_{\rm wd,cos}~[\rm{cm\,s^{-2}}]$ *     &  $-$    & 7.66      \\

  Brown dwarf       & $T_{\mathrm{eff,bd,q}}$\,[K]    &  1,000-3,600&$1,351\pm 114$         \\
  &    log($g)_{\rm bd}~[\mathrm{cm\,s}^{-2}]$ *     &  $-$    & 5.0     \\
        &  $Z$ [$Z_{\odot}$] *   &  $-$  & 1.0   \\

  Disc (H Slab)      & $T_{\mathrm{eff,disc,q}}$\,[K]    &  4,500-9,500&$5,928\pm 394$         \\
  &    Thickness [cm]     &  $10^{4}-5\times10^{8}$    & $(1.8\pm 0.9)\times10^7$    \\
        &  Gas Pressure $\rm{[dyn\,\,cm^{-2}]}$   &  $50-1\,600$  & $114\pm43$ \\

\hline
*Fixed
\end{tabular}
\end{suptable}

\clearpage 

\section*{Data availability}
The \textit{HST} data used in this work are public and can be accessed via the Barbara A. Mikulski Archive for Space Telescopes (\href{https://mast.stsci.edu/}{https://mast.stsci.edu/}).
The MESA files and code required to reproduce our simulations will be publicly available via Zenodo (\href{ https://doi.org/10.5281/23131554}{ https://doi.org/10.5281/23131554}).

\section*{Code availability}

This research made extensive use of Astropy (http://www.astropy.org) a community-developed core Python package for Astronomy \cite{astropy:2013, astropy:2018}. The CalCOS pipeline was implemented following the Jupyter Notebook Walkthroughs for COS Data Processing from the Space Telescope Science Institute \footnote{Available at (\href{https://github.com/spacetelescope/notebooks/blob/master/notebooks/COS/SplitTag/SplitTag.ipynb}{https://github.com/spacetelescope/notebooks/blob/master/notebooks/COS/SplitTag/SplitTag.ipynb})}. The COS lightcurve extraction was done with the \textsc{lightcurve} python package developed by Justin Ely\footnote{available at (\href{https://github.com/justincely/lightcurve}{https://github.com/justincely/lightcurve})}.

\bibliography{V3101Cyg}

Correspondence and requests for materials should be addressed to Sergio H. Ramirez.

\section*{Acknowledgements} 
We acknowledge with thanks the variable star observations
from the The American Association of Variable Star Observers (AAVSO) International Database contributed by observers worldwide. This project has received funding from
the European Research Council (ERC) under the European
Union’s Horizon 2020 research and innovation programme
(Grant agreement No. 101020057). This work is supported by  the National Natural Science Foundation of China (NSFC, Nos. W2632018, 12288102, 12125303), the Strategic Priority Research Program of the Chinese Academy of Sciences (grant Nos. XDB1160303, XDB1160300, XDB1160000, XDB1160200, XDB1160201), the CAS Project for Young Scientists in Basic Research (YSBR-148), the Yunnan Revitalization Talent Support Program "YunLing Scholar" project, International Centre of Supernovae (ICESUN), Yunnan Key Laboratory of Supernova Research (No. 202505AV340004),  the New Cornerstone Science Foundation through the XPLORER PRlZE, and the Yunnan Revitalization Talent Support Program-Science \& Technology Champion Project (No. 202305AB350003). DB acknowledges support from the São Paulo Research Foundation (FAPESP), Brazil, Process Numbers {\#2024/03736-2} and {\#2025/00817-4}. O.T. acknowledges Proyectos Internos USM 2025 – PI\_LII\_2025\_03 and FONDECYT Iniciación 11260733.

\section*{Author contributions} 

All authors contributed to the work presented in this paper. The manuscript was written by SHR, with contributions by BTG, SS and DB. The white dwarf atmosphere models were computed by BTG and DK. The white dwarf fitting was performed by SS and AFP. The abundance measurements were conducted by SS and SHR. The MESA modelling was performed by DB. The photometric analyses, SED fit, radial velocity analyses and the COS lightcurve analysis were performed by SHR. OT and SHR reduced the COS observations. BTG and FLV performed the emission line modelling.

\section*{Competing interests statement} 
The authors declare no competing interests.

\end{document}